\documentclass[fleqn,usenatbib]{mnras}
\usepackage{newtxtext,newtxmath}
\usepackage[T1]{fontenc}
\usepackage{siunitx}
\usepackage{amsmath}
\usepackage{graphicx}
\usepackage{booktabs}
\usepackage{longtable}
\usepackage{pdflscape}
\usepackage{array}
\usepackage{multirow}
\usepackage{makecell}
\usepackage{float}
\usepackage{capt-of}
\usepackage{tikz}
\usepackage{ragged2e}
\usepackage{verbatim}
\usepackage[normalem]{ulem}
\usepackage{orcidlink}
\newcommand{\rev}[1]{#1}

\renewcommand{\arraystretch}{0.9} 
\usepackage{tabularx}
\hypersetup{hypertexnames=false}
\title[Pulsar RVM Geometry with FAST and MeerKAT]
{Pulsar RVM Geometry with FAST and MeerKAT: Cross-telescope Reproducibility and Population Trends}
\author[Lei et al.]{
Hai Lei\,\orcidlink{0009-0005-1848-0553},$^{1,2}$\thanks{E-mail: seathunderai@gmail.com; hgwang@gzhu.edu.cn},
H. G. Wang\,\orcidlink{0000-0002-2044-5184},$^{1,2}$\textcolor{blue}{\footnotemark[1]}
Xiong Jiang\,\orcidlink{0009-0004-3221-2603},$^{3,4}$
H. Tong\,\orcidlink{0000-0001-7120-4076},$^{1,2}$
P. F. Wang\,\orcidlink{0000-0002-6437-0487},$^{5,6,7}$
Xiancong Wu\,\orcidlink{0000-0002-9119-1388},$^{1,2}$
\newauthor
Chengbing Lyu\,\orcidlink{0009-0003-8221-9611},$^{1,2}$
Rui Luo\,\orcidlink{0000-0002-4300-121X},$^{1,2}$
Shiqian Zhao\,\orcidlink{0009-0006-1500-441X},$^{1,2}$
Xu Zhu\,\orcidlink{0009-0002-3083-675X},$^{1,2}$
and Y. R. Zhang\,\orcidlink{0000-0002-8881-4126}$^{1,2}$
\\
$^{1}$School of Physics and Materials Science, Guangzhou University, Guangzhou 510006, People's Republic of China\\
$^{2}$National Astronomical Data Center, the Great Bay Area, Higher Education Mega Center, Guangzhou 510006, P.R. China\\
$^{3}$Key Laboratory of Dark Matter and Space Astronomy, Purple Mountain Observatory,
Chinese Academy of Sciences, Nanjing 210023, People's Republic of China\\
$^{4}$School of Astronomy and Space Science, University of Science and Technology of China, Hefei, Anhui 230026, People's Republic of China\\
$^{5}$National Astronomical Observatories, Chinese Academy of Sciences, Jia-20 Datun Road, Chaoyang District, Beijing 100012, China\\
$^{6}$School of Astronomy and Space Science, University of Chinese Academy of Sciences, Beijing 100049, China\\
$^{7}$Key Laboratory of Radio Astronomy and Technology, Chinese Academy of Sciences, Beijing 100101, China
}
\date{}
\pubyear{2026}

\begin{document}
\raggedbottom
\hypertarget{Hfootnote.1}{}
\label{firstpage}
\pagerange{\pageref{firstpage}--\pageref{lastpage}}
\maketitle

\begin{abstract}
We present a uniform re-analysis of the published MeerKAT Thousand-Pulsar-Array and
selected FAST pulsar polarization samples, using a common Bayesian RVM-fitting framework
and quality control. The resulting sample comprises 520 observations of 480
non-interpulse pulsars, including 40 pulsars in common between the two telescope
samples, enabling assessment of the cross-telescope reproducibility of
\rev{RVM-derived quantities} at both the \rev{source-by-source} and population levels.
For common sources, \rev{the magnitude of the PA gradient at the inflection point, $|K|$,} shows the strongest cross-telescope rank correlation ($\rho_{\rm S}=0.91$), and $|\beta|$ is
comparatively stable, whereas $\alpha$ is less robust because of the intrinsic
$\alpha$--$\beta$ degeneracy and limited PA coverage. \rev{In addition, a coherent superposition of
orthogonal polarization modes may produce departures from the RVM PA swing and elevate \(\chi^2_\nu\)}
values. Pulse width increases with
\(|\beta|\) (\(\rho_{\rm S}=0.30\)--0.45). In the
combined sample, higher linear-polarization fractions occur mainly at shorter
periods and larger $|\beta|$; at comparable $|\beta|$, the
linear-polarization fraction decreases by approximately 0.18 per decade in
spin period. In the characteristic-age subsample, median \(\lvert K\rvert\)
varies non-monotonically with age, with a \rev{broad maximum at
\(10^{6}\)--\(10^{7}\,\mathrm{yr}\)}.
\rev{The PA inflection point lags the profile midpoint} in about 62 per cent
of the width-filtered observations. These results demonstrate that 
\(|K|\) and \(|\beta|\) are more reproducible across telescopes than \(\alpha\), while
the statistical comparison of the two telescope samples shows consistent
population trends and, in the combined sample, reveals empirical associations
among pulsar geometry, polarization, and spin properties across a broader
parameter space.
\end{abstract}

\setlength{\tabcolsep}{10pt} 
\begin{table*}
\centering
\caption{Selected Pulsar Polarization Samples}
\label{table:T1}
\begin{tabular*}{0.85\textwidth}{@{\extracolsep{\fill}}ccccccccc}
\toprule
Project & Telescope & Freq. (MHz) & Sky ($\delta$) & Obs. & RVMs & IP & MSP & Sample \\
\midrule
TPA & MeerKAT & 856--1712 & $\lesssim +20^\circ$ & 1267 & 432 & 21 & 0 & 411 (S1) \\
GPPS+Tgt. & FAST & 1048--1452 & $\gtrsim -14^\circ$ & 682 & 190 & 12 & 8 & 170 (S2) \\
\bottomrule
\end{tabular*}
\par\smallskip
\parbox{0.85\textwidth}{\footnotesize
Abbreviations:
TPA = Thousand-Pulsar Array;
GPPS = Galactic Plane Pulsar Snapshot survey;
Tgt. = targeted polarization programmes (FAST project IDs: PT2020\_0087, PT2020\_0161, PT2020\_0164, PT2021\_0051, PT2022\_0169);
Obs. = total observed, drawn from \citet{2023MNRAS.520.4582P} and \citet{2023RAA....23j4002W};
RVMs = RVM-compatible entries adopted from \citet{2023MNRAS.520.4801J}
(Appendix Table~A1) and \citet{2023RAA....23j4002W};
IP = interpulse cases within the RVMs;
MSP = millisecond pulsars ($P < 30$ ms) within the RVMs.
}
\end{table*}

\section{Introduction}
\label{sec:S1}

Polarization observations provide one of the most direct probes of pulsar
magnetospheric geometry and emission physics
(\citealp{2022ARA&A..60..495P}; {\citealp{2023MNRAS.520.4961O}}). The variation of the linear polarization
position angle (PA) across pulse phase traces the projected magnetic-field
orientation on the plane of the sky and is commonly interpreted using the
Rotating Vector Model (RVM; \citealt{1969ApL.....3..225R}). In the standard
RVM picture, the observed PA swing follows the projected orientation of an
approximately dipolar magnetic field as the magnetic axis rotates past the
observer's line of sight. The geometry is determined primarily by the magnetic
inclination angle \(\alpha\) and the \rev{impact angle \(\beta\)}, which
describes the closest approach of the line of sight to the magnetic axis.
These parameters have been widely used to study emission-beam structure
(\citealp[e.g.,][]{2014ApJ...789...73W}; {\citealp{2023MNRAS.520..314W,2025AA704A214J,2026MNRAS.546ag164D}}), emission height
(\citealp[e.g.,][]{1991ApJ...370..643B}; {\citealp{2025RAA....25k5021T}}),
and {age-dependent population trends}
(\citealp[e.g.,][]{1986ApJ...307..535C}; {\mbox{\citealp{2010MNRAS.402.1317Y}}}; {\mbox{\citealp{2017MNRAS.466.2325A}}}).
Under this model, the PA \(\psi\) as a function of pulse phase \(\phi\)
can be written as
\begin{equation}
\tan(\psi - \psi_0) =
\frac{\sin\alpha \sin(\phi - \phi_0)}
{\sin\zeta \cos\alpha - \cos\zeta \sin\alpha \cos(\phi - \phi_0)},
\label{eq:rvm}
\end{equation}
where \(\zeta=\alpha+\beta\).

In principle, the relative orientation between the magnetic and rotational
axes can be constrained by fitting the PA swing
\citep[e.g.,][]{2019MNRAS.490.4565J}.
In practice, however, many pulsars deviate from the ideal S-shaped curve
predicted by the RVM. Large-sample studies indicate that well-behaved RVM
swings are observed only in a subset of pulsars
\citep[e.g.,][]{2023MNRAS.520.4801J,2023RAA....23j4002W}.
Such deviations may arise from
magnetospheric propagation effects \citep[e.g.,][]{2012MNRAS.425..814B},
orthogonal polarization-mode transitions (e.g., {\citealt{1969ApJ...158L...1E}}; \citealt{1975PASA....2..334M}), and finite-altitude or
rotational distortions of the magnetic-field geometry \citep[e.g.,][]{2012ApJ...755..137C}.
RVM fitting is also subject to strong parameter degeneracies, particularly
between \(\alpha\) and \(\beta\)
\citep[e.g.,][]{2001ApJ...553..341E}. When the polarized emission spans only
a narrow range of pulse longitude or the available PA coverage is limited,
\(\alpha\) and \(\beta\) can be difficult to determine separately: different
\(\alpha\)--\(\beta\) combinations can produce nearly identical PA curves.
This degeneracy produces broad, correlated posteriors in the
\(\alpha\)--\(\beta\) plane \citep[e.g.,][]{2015MNRAS.446.3367R}, and the
representative values may depend on the fitting method. By contrast, quantities that directly
reflect the local steepness of the PA swing can remain more stable than the
individual geometric angles. 

Observations with FAST and MeerKAT in recent years have improved the sensitivity of
pulsar polarization measurements and expanded
the available samples of high-quality PA traverses
({\mbox{\citealp[e.g.,][]{2021MNRAS.505.4483S}}}; \citealp{2023MNRAS.520.4582P,2023RAA....23j4002W}; {\mbox{\citealp{2024MNRAS.530.4839J}}}).
The two facilities provide large and complementary polarization samples with
different sky coverage, observing bands, instrumental systems, and calibration
procedures.
Analysing these datasets in a common inference framework enlarges
the available RVM sample and tests whether RVM-derived geometric quantities
and {population trends} are reproducible across telescopes.

Previous large-sample studies analysed the MeerKAT and FAST polarization
samples with different aims, fitting procedures, and uncertainty
definitions. Using MeerKAT observations of 854 pulsars,
\citet{2023MNRAS.520.4801J} investigated the applicability of the RVM and its
implications for polarization modes, circular polarization, and emission
heights, but did not provide source-by-source quantitative estimates of
RVM-derived geometric parameters. Based on {FAST polarization observations of}
682 pulsars, \citet{2023RAA....23j4002W} derived geometric constraints for
190 sources with suitable PA traverses using a grid-based Stokes-\(Q/U\)
fitting approach. Therefore, differences in inference methods, uncertainty
definitions, and sample selection criteria prevent a direct comparison of the
geometric constraints obtained from these two {separately acquired} polarization
datasets. 

Building on the published MeerKAT and FAST polarization samples
\citep{2023MNRAS.520.4801J,2023RAA....23j4002W}, we re-examine the pulsars
suitable for RVM analysis and derive their geometric parameters using a
common Bayesian fitting framework and consistent quality-control criteria. We
incorporate phase-dependent PA uncertainties and use two-dimensional
kernel-density estimation to identify representative solutions in correlated
or multimodal posteriors.
The final sample contains
520 polarization observations of 480 non-interpulse pulsars, including 40
sources observed by both telescopes. We use the two samples to test the cross-telescope reproducibility of
RVM-derived quantities and to determine which remain robust against intrinsic
parameter degeneracies and observational limitations. The 40 common pulsars
provide a direct source-by-source comparison, while the full combined sample
is used to assess population-level relations. 

This paper is organized as follows. Section~\ref{sec:S2} describes the sample
selection and data reduction. Section~\ref{sec:S3} presents the RVM analysis
and Bayesian inference framework. Section~\ref{sec:S4} reports the RVM fitting
results and cross-telescope reproducibility. Section~\ref{sec:S6} discusses
the empirical population trends, and Section~\ref{sec:S7} summarizes the
conclusions.

\section{Sample Selection and Data Reduction}
\label{sec:S2}

\subsection{Observational samples}
\label{sec:S21}

We constructed the parent sample by screening the published MeerKAT and FAST
polarization profiles and their associated classifications. We restricted the
sample to pulsars with spin periods \(P \geq 30\,\mathrm{ms}\). Millisecond
pulsars were excluded because their recycled {evolutionary histories} and
associated magnetospheric properties may introduce additional geometric
complexities \citep{2011MNRAS.415.1703C}. Interpulse pulsars were also excluded because their emission geometries
require separate treatment involving multiple magnetic poles and have been
extensively investigated in dedicated studies
\citep[e.g.,][]{2019MNRAS.490.4565J,2025ApJ...983..179S};
the present work instead focuses on non-interpulse emission geometries.
The southern-sky sample was drawn from the Thousand-Pulsar-Array (TPA) project
conducted with MeerKAT \citep{2023MNRAS.520.4582P}, which observed 1267
pulsars\footnote{\url{https://zenodo.org/records/7272361}} in the
856--1712~MHz band. Among them, 854 pulsars have reliable Stokes parameter
measurements and more than 10 independent PA data points across the pulse
profile. \citet{2023MNRAS.520.4801J} attempted RVM fitting for these 854
sources but did not report source-by-source RVM geometry solutions. Their
Table~1 reports 431 RVM-like pulsars, whereas Appendix Table~A1 lists 432
RVM-like entries. We construct the sample directly from the entries listed
in Table~A1. After excluding 21 entries associated with interpulse components
and marked with M or I suffixes, 411 non-interpulse pulsars were retained in
the MeerKAT subsample. The northern-sky sample was based on FAST observations obtained between 2019
and 2022, including the Galactic Plane Pulsar Snapshot (GPPS) survey
\citep{2021RAA....21..107H} and several targeted polarization programmes. In the
1048--1452~MHz band, polarization signals were detected from 682
pulsars\footnote{\url{http://zmtt.bao.ac.cn/psr-fast}}. Approximately 190 of
these show the characteristic S-shaped PA swings expected from the RVM
\citep{2023RAA....23j4002W}. After excluding eight millisecond pulsars and
12 interpulse pulsars, 170 pulsars were retained in the FAST subsample.

After applying these initial selections, the parent sample contains 581 polarization
profiles, comprising 411 profiles from TPA and 170 profiles from GPPS and targeted
FAST observations, hereafter referred to as S1 and S2, respectively. Further
details of the samples are summarized in Table~\ref{table:T1}. The two parent samples contain 47 pulsars in common, providing a direct cross-telescope comparison sample. The subset entering the final paired comparison is determined after applying the uniform RVM-selection criteria described in Section~\ref{sec:S4}.
The two samples cover complementary parts of the sky: MeerKAT primarily observes
the southern sky, \(\delta \lesssim +20^\circ\), while FAST covers the northern
sky, \(\delta \gtrsim -14^\circ\). Together, they cover most of the Galactic
pulsar population accessible to these facilities. The two telescopes use
different polarization-calibration schemes. MeerKAT uses an array-based
model and stable calibration sources
\citep{2021MNRAS.505.4483S}, while FAST employs a 1.1~K noise diode as the
calibration standard \citep{2020RAA....20...64J} and monitors system stability
through inter-beam consistency checks. After telescope-specific calibration,
both datasets were processed with the same downstream PA-extraction and
RVM-analysis procedure.

\subsection{Data reduction}
\label{sec:S22}

We used the \texttt{pdv} tool from the \textsc{psrchive} software
suite\footnote{\url{https://psrchive.sourceforge.net}}
\citep{2004PASA...21..302H} to extract the Stokes parameters
\((I,Q,U,V)\) from integrated pulse profiles. The PA was derived from the
Stokes \(Q\) and \(U\) components and retained only in phase bins where the
linearly polarized intensity exceeded \(2\sigma\), where \(\sigma\) denotes the
root-mean-square noise level in the off-pulse region. The PA uncertainties
were estimated using the analytic prescription of \citet{1993A&A...274..968N},
which relates the PA error to the signal-to-noise ratio of the linear
polarization; implementation details are given by
\citet{2001ApJ...553..341E}. \rev{The pulse-longitude zero point was defined at the peak of the
total-intensity profile, \(\phi=0^\circ\)}
\citep{2023MNRAS.520.4801J}.
Discontinuities caused by OPM transitions and PA jumps were corrected by
applying \(\pm n\times90^\circ\) adjustments to the affected PA segments,
so that the PA track followed a continuous RVM-like S-shaped curve
\citep{2019MNRAS.490.4565J}. The OPM correction changes only the \(90^\circ\) ambiguity of the PA reference and does not modify the underlying \rev{PA gradient} within individual polarization modes.
We then visually inspected the PA traverse and excluded only localized, contiguous longitude intervals that showed clear departures from the RVM-like track after OPM correction, while retaining the remaining PA measurements. A similar treatment was adopted by \citet{2001ApJ...553..341E} for PSR B1541+09, where the anomalous central longitude region was left unweighted in the RVM fit. The total-intensity
profile was smoothed using an 11-bin, second-order Savitzky--Golay filter.
Within a phase window encompassing the pulse emission,
$W_{3\sigma}$ was defined as the separation between the
centres of the first and last phase bins whose smoothed
intensities exceed the $3\sigma_{I,\rm raw}$ threshold.
Here, $\sigma_{I,\rm raw}$ denotes the off-pulse rms noise
measured from the original normalized profile.
The uncertainty in $W_{3\sigma}$ was estimated using
first-order error propagation, accounting for both
intensity noise and finite phase-sampling resolution
(see Appendix~{\ref{app:width_uncertainty}}).
The \rev{profile-midpoint phase} was defined as
\rev{\(\phi_m=(\phi_{\rm lead}+\phi_{\rm trail})/2\)}.
The linear polarization fraction \(L/I\) and absolute circular polarization
fraction \(|V|/I\), together with their uncertainties, were calculated
following \citet{2023RAA....23j4002W}; the latter uses the phase-resolved
absolute Stokes \(V\) intensity and its corresponding uncertainty.
We adopted the observer's convention used in earlier RVM studies
\citep{2001ApJ...553..341E}; the original parameters
\(\alpha_{\rm orig}\) and \(\beta_{\rm orig}\) were transformed as
\(\alpha = 180^\circ-\alpha_{\rm orig}\) and
\(\beta = -\beta_{\rm orig}\).

\begin{figure*}
    \centering
     \hspace*{0.0cm}    % 第一行
    \begin{minipage}{0.46\textwidth}
      \includegraphics[width=7.5cm]{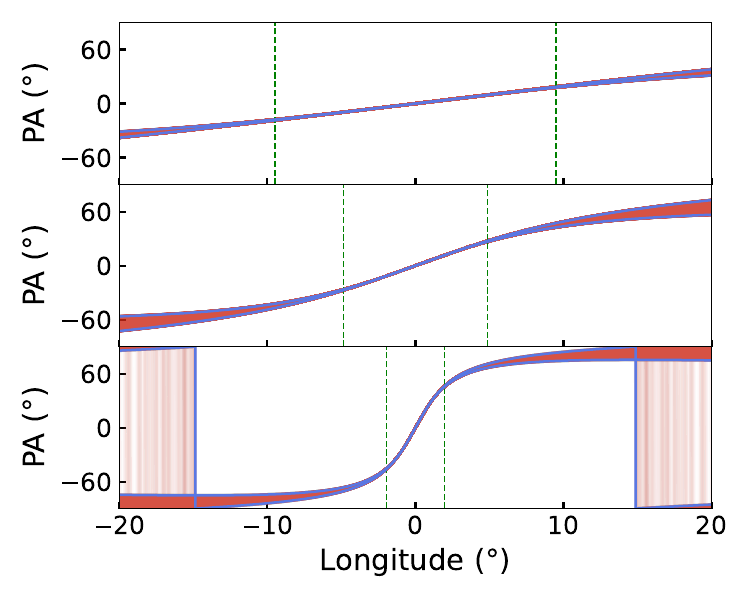}
    \end{minipage}%
    \hspace{0.02\textwidth}%
    \begin{minipage}{0.46\textwidth}
      \includegraphics[width=7.5cm]{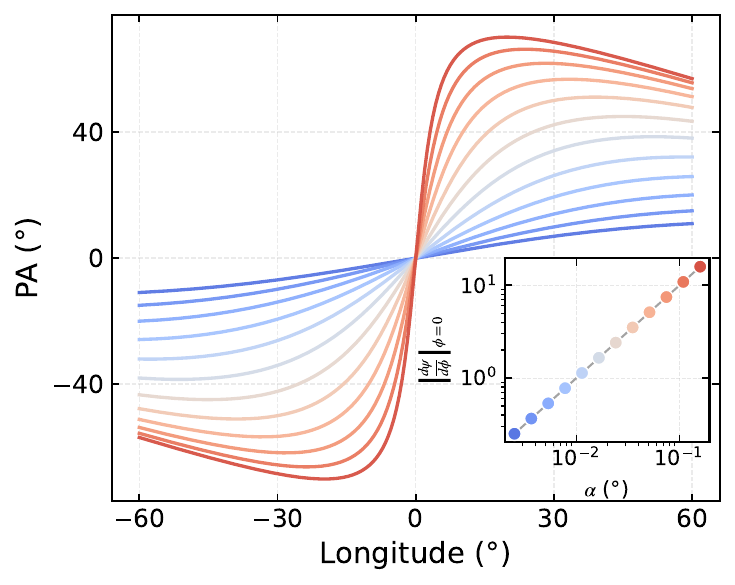}
    \end{minipage}%
    
\caption{\textbf{Left panel:} Simulated PA curves from the RVM for different values of $|K|$ ($|K|=2,6,30$, from top to bottom) with  $\alpha$ between $5^\circ$ and $175^\circ$. Red curves show realizations of $(\alpha,\beta)$ satisfying $|\sin\alpha/\sin\beta| \approx |K|$, while the blue curves mark the boundaries of the sampled parameter space. Green dashed lines indicate pulse phases where the PA difference is $\sim1^\circ$; their separation defines the degeneracy width $W_{\rm deg}$. 
\textbf{Right panel:} RVM PA curves for different  $\alpha$ at a fixed \rev{impact angle $\beta$}=$0.01^\circ$. Colours correspond to $\alpha$ values ranging from $10^{-2.2}$ to $1^\circ$ (uniform in log space). The inset shows the \rev{PA gradient} at $\phi=0$, $|\mathrm{d}\psi/\mathrm{d}\phi|_{\phi=0}$, as a function of $\alpha$.}
\par\smallskip\noindent\textit{Alt text: Left, simulated RVM position-angle curves for three \rev{PA-gradient}
magnitudes, showing that larger \(|K|\) produces a steeper swing and a narrower
degeneracy region. Right, RVM curves at a fixed small \rev{impact angle} illustrating
near-aligned extreme geometric solutions, with an inset showing the variation
of the \rev{PA-gradient magnitude} with \rev{magnetic inclination angle \(\alpha\)}.}
\label{fig:F1}
\end{figure*}

\section{Rotating Vector Model Analysis and Bayesian Inference Framework} \label{sec:S3}

\subsection{Review of earlier RVM fits}
\label{sec:S31}

Early applications of the RVM were limited to bright pulsars with
high-signal-to-noise polarization data. Phase bins were typically retained
only when the linearly polarized intensity \(L\) exceeded 5--10 times the
RMS noise \citep{1991ApJ...370..643B}, while regions affected by
orthogonal polarization-mode (OPM) transitions were excluded
\citep{1980ApJS...42..143B}. For most normal pulsars with duty cycles
below 10 per cent \citep[e.g.,][]{1988MNRAS.234..477L}, limited phase
coverage or narrow polarization profiles introduce strong degeneracies
between \(\alpha\) and \(\beta\) \citep[e.g.,][]{2001ApJ...553..341E}.
Different \(\alpha\)--\(\beta\) combinations can produce similar PA curves,
yielding non-unique geometric solutions. In contrast, pulsars with both a
main pulse (MP) and an interpulse (IP) sample emission from both magnetic
poles and can yield substantially better geometric constraints
\citep[e.g.,][]{2019MNRAS.490.4565J}.

Earlier RVM analyses have adopted a range of fitting strategies: (1) Grid-based
Stokes-\(Q/U\) fitting, as used by \citet{2023RAA....23j4002W} with the
PSRMODEL module of \textsc{psrchive} \citep{2004PASA...21..302H}, minimizes residuals
in Stokes space over a grid of geometric parameters. Because the fit is not performed directly on the PA
measurements and their longitude-dependent uncertainties,
low-linear-polarization bins can affect the solution if they are not
adequately weighted or masked, and the inferred constraints depend on the
grid resolution. (2) PA curves can also be fitted directly with non-linear
least-squares methods. \citet{2001ApJ...553..341E} introduced confidence-based
weighting to account for the non-Gaussian PA statistics at low
linear-polarization signal-to-noise ratio. Such fits are efficient for
high-quality PA traverses, although they can remain sensitive to the initial
parameters and usually return approximately symmetric uncertainties.
(3) Posterior-sampling methods, including MCMC, instead describe the full
parameter posterior and can retain correlated or asymmetric uncertainties
\citep[e.g.,][]{2019MNRAS.490.4565J}. Geometric constraints are generally
stronger for broad, smooth PA traverses and for interpulse pulsars, where the
degeneracy is reduced.

To address the limitations of the approaches described above, we adopt a
uniform two-stage Bayesian RVM framework and apply the same fitting and
quality-control procedures to both S1 and S2, providing comparable geometric
estimates for population analysis. Before describing the detailed inference
procedure in Section~\ref{sec:S34}, Section~\ref{sec:S32} examines the
identifiability of \(\alpha\) under RVM parameter degeneracy.

\subsection{Constraints on \texorpdfstring{\(\alpha\)}{alpha} in RVM fits}
\label{sec:S32}

The magnetic inclination angle \(\alpha\) is often more weakly constrained in
RVM fitting than the impact angle \(\beta\) \citep{2023RAA....23j4002W}. To
examine when \(\alpha\) can be distinguished among otherwise degenerate RVM
solutions, we simulate PA curves for \(|K|=2,6,30\) (Fig.~\ref{fig:F1}, left
panel). We select \(\alpha\in[5^\circ,175^\circ]\) and parameter combinations
satisfying \(\lvert\sin\alpha/\sin\beta\rvert\simeq\lvert K\rvert\). This range
is used only in these simulations. For each \(|K|\), we adopt a fixed
PA-difference threshold of \(1^\circ\) and define the
degeneracy width as \(W_{{\rm deg},j}=|\phi_{2,j}-\phi_{1,j}|\),
where \(\phi_{1,j}\) and \(\phi_{2,j}\) are the longitudes at which the two
boundary RVM curves differ by \(1^\circ\). Within this interval, PA swings
from different \(\alpha\) values are difficult to distinguish; outside it, the
curves separate and the constraint on \(\alpha\) improves. As \(|K|\)
increases, \(W_{\rm deg}\) becomes narrower, showing that steeper PA swings
provide more information for distinguishing \(\alpha\).

The simulation-defined \(W_{\rm deg}\) provides a useful reference for
comparison with the observed valid-PA coverage \(W_p\), although the two
quantities are defined differently. In general, a larger \(|K|\), wider
\(W_p\), and higher signal-to-noise ratio all improve the constraint on
\(\alpha\). In the absence of secular geometric changes such as precession,
the intrinsic \(|K|\) is primarily determined by the viewing geometry and is
therefore expected to remain relatively stable. In contrast, the measurable
PA coverage \(W_p\) can vary with observing frequency and sensitivity.
Frequency-dependent emission heights and pulse-width evolution can modify
the observable emission window
\citep[e.g.,][]{1978ApJ...222.1006C,2014ApJS..215...11C},
while sufficiently sensitive observations can reveal weak emission that is
undetectable at lower sensitivity
\citep[e.g.,][]{2025ApJ...985...57W}.
These effects can in turn change the measurable PA range, while sensitivity
also affects the precision of the individual PA measurements.

\subsection{Extreme solutions and the \texorpdfstring{\(|K|\)}{|K|} constraint}
\label{sec:S33}

Although the RVM can reproduce the characteristic S-shaped PA swing, the
fitted parameters sometimes converge to geometrically extreme solutions, such
as \(\alpha\rightarrow0^\circ\) or \(180^\circ\) with
\(|\beta|\rightarrow0^\circ\), even when the residuals are small. The
behaviour of such near-aligned extreme geometries is illustrated by the
simulations in the right panel of Fig.~\ref{fig:F1}. Even for a small magnetic
inclination angle, a sufficiently small impact angle can still produce a steep
PA swing. Previous
studies have attempted to alleviate this problem by restricting the parameter
space \citep{2023MNRAS.520.4801J} or smoothing the \(\chi^2\) surface
\citep{2023RAA....23j4002W}. These solutions may correspond to
nearly aligned or anti-aligned geometries, although they can also arise from
parameter degeneracies in limited PA coverage. In the former case, the line
of sight can remain close to the magnetic pole and within the radio-emitting
beam over a substantial fraction of the rotation, rather than making a single
brief passage through the beam. For appropriate
combinations of \(\alpha\) and \(\beta\), the projected magnetic-axis direction
on the plane of the sky may vary only weakly across the observed pulse window,
so that the associated PA swing can appear nearly flat;
a sufficiently broad emitting region can therefore remain visible over a wide
range of pulse longitude.

\rev{The PA gradient at the inflection point \(\phi_0\)} is
\begin{equation}
K \equiv \left(\frac{\mathrm{d}\psi}{\mathrm{d}\phi}\right)_{\phi=\phi_0}
= \frac{\sin\alpha}{\sin\beta}.
\label{eq:pa_slope}
\end{equation}
As illustrated in Section~\ref{sec:S32}, different combinations
of \(\alpha\) and \(\beta\) can preserve nearly the same \(|K|\) and therefore
produce similar local PA swings. Consequently, a \rev{large \(|K|\)} does not
uniquely determine the geometry. We therefore do not use \(|K|\) alone to
reject extreme geometries; instead, it is treated as the RVM-derived quantity
most directly constrained by the local \rev{PA gradient}.

\renewcommand{\arraystretch}{1.25}
\begin{table*}

\setlength{\tabcolsep}{1pt}
\centering
{\fontsize{8pt}{10pt}\selectfont
\caption{Comparison of RVM fitting parameters for selected pulsars}
\label{tab:T2}

\begin{tabular*}{\textwidth}{@{\extracolsep{\fill}}cccccccccccc}
\toprule
\multirow{2}{*}{PSR} & 
\multicolumn{3}{c}{EW01} & & 
\multicolumn{7}{c}{Our Fit} \\
\cmidrule(lr){2-4}\cmidrule(lr){6-12}
  & $\alpha_0\ (^{\circ})$ & $\beta_0\ (^{\circ})$ & $\phi_0\ (^{\circ})$ & 
  & $\alpha_0\ (^{\circ})$ & $\beta_0\ (^{\circ})$ & $\phi_0\ (^{\circ})$ & $\psi_0\ (^{\circ})$ & $\chi^2_{\nu}$ & $|K|$ & $W_{p}\ (^{\circ})$ \\
\midrule
J0304+1932 &$\mathrm{162.4} \pm {11.8}$ & $\mathrm{0.96}\pm {0.63}$ & $\mathrm{-3.710}\pm{0.006}$   &  &$\mathrm{157.4}^{+13.6}_{-11.2}$ & $\mathrm{1.2}^{+0.5}_{-0.7}$ & $\mathrm{-3.5}$ & $\mathrm{-56.9}^{+0.2}_{-0.2}$ & $\mathrm{20.6}$ & $\mathrm{17.9}^{+0.1}_{-0.1}$ & $\mathrm{19.7}$ \\
J0528+2200 &
$\mathrm{116.8}\pm{4.6}$ & $\mathrm{1.50}\pm{0.08}$ & $\mathrm{-5.8}\pm{0.02}$  & &$\mathrm{115.8}^{+8.5}_{-7.7}$ & $\mathrm{1.5}^{+0.2}_{-0.1}$ & $\mathrm{-5.7}$ & $\mathrm{31.8}^{+0.2}_{-0.2}$ & $\mathrm{10.7}$ & $\mathrm{34.0}^{+0.9}_{-0.7}$ & $\mathrm{19.7}$ \\
J0659+1414 &
$\mathrm{29}\pm{23}$ & $\mathrm{8.9}\pm{6.9}$ & $\mathrm{14.9}\pm{0.7}$ & &$\mathrm{29.0}^{+7.1}_{-14.8}$ & $\mathrm{9.2}^{+2.1}_{-4.6}$ & $\mathrm{14.9}^{+3.8}_{-1.0}$ & $\mathrm{-26.3}^{+3.6}_{-17.5}$ & $\mathrm{0.7}$ & $\mathrm{3.0}^{+0.1}_{-0.1}$ & $\mathrm{35.3}$ \\
J0826+2637&$\mathrm{89.9}\pm{0.7}$ & $\mathrm{-3.03}\pm{0.01}$ & $\mathrm{1.33}\pm{0.01}$ &  &$\mathrm{94.6}^{+9.1}_{-9.0}$ & $\mathrm{-3.1}^{+0.1}$ & $\mathrm{1.1}^{+0.1}_{-0.1}$ & $\mathrm{-25.4}^{+1.2}_{-1.3}$ & $\mathrm{9.1}$ & $\mathrm{18.6}^{+0.1}_{-0.2}$ & $\mathrm{42.9}$ \\
J0953+0755&
$\mathrm{105.4}\pm{0.5}$ & $\mathrm{-22}\pm{0.1}$ & $\mathrm{-11.9}\pm{0.2}$ &  &$\mathrm{112.2}^{+0.2}_{-1.1}$ & $\mathrm{-23.8}^{+0.2}_{-0.1}$ & $\mathrm{-11.6}^{+0.7}_{-0.6}$ & $\mathrm{22.6}^{+1.1}_{-1.2}$ & $\mathrm{2.6}$ & $\mathrm{2.3}$ & $\mathrm{99.2}$ \\
J1543+0929 &
$\mathrm{131.00}\pm{5.67}$ & $\mathrm{-20.23}\pm{2.26}$ & $\mathrm{62.50}\pm{0.37}$ &  &$\mathrm{132.7}^{+12.4}_{-10.9}$ & $\mathrm{-19.6}^{+5.1}_{-4.2}$ & $\mathrm{61.0}^{+1.0}_{-1.0}$ & $\mathrm{85.3}^{+1.8}_{-1.9}$ & $\mathrm{1.5}$ & $\mathrm{2.2}^{+0.2}_{-0.1}$ & $\mathrm{79.5}$ \\
J1841+0912&
$\mathrm{86.1}\pm{11.4}$ & $\mathrm{2.30}\pm{0.04}$ & $\mathrm{-0.34}\pm{0.02}$ &  & $\mathrm{102.7}^{+61.2}_{-61.8}$ & $\mathrm{2.2}^{+0.1}_{-1.6}$ & $\mathrm{0.5}^{+0.1}_{-0.1}$ & $\mathrm{-63.5}^{+1.3}_{-1.5}$ & $\mathrm{11.7}$ & $\mathrm{25.0}^{+0.8}_{-0.7}$ & $\mathrm{8.5}$ \\
J1917+1353 &$\mathrm{73.0}\pm{19.4}$ & $\mathrm{5.4}\pm{0.5}$ & $\mathrm{6.8}\pm{0.1}$ & &  $\mathrm{71.6}^{+14.6}_{-17.4}$ & $\mathrm{5.3}^{+0.3}_{-0.8}$ & $\mathrm{6.9}^{+0.5}_{-0.3}$ & $\mathrm{-10.2}^{+3.0}_{-4.7}$ & $\mathrm{2.4}$ & $\mathrm{10.2}^{+0.2}_{-0.2}$ & $\mathrm{27.1}$ \\
J1918+1444 &$\mathrm{118.0}\pm{33.4}$ & $\mathrm{-1.00}\pm{0.33}$ & $\mathrm{0.38}\pm{0.01}$ & &$\mathrm{112.7}^{+49.2}_{-49.2}$ & $\mathrm{-1.1}^{+0.7}_{-0.1}$ & $\mathrm{0.6}$ & $\mathrm{47.5}^{+1.0}_{-0.9}$ & $\mathrm{8.2}$ & $\mathrm{49.2}^{+0.9}_{-1.3}$ & $\mathrm{10.6}$ \\
J1932+1059&$\mathrm{35.97}\pm{0.95}$ & $\mathrm{25.55}\pm{0.87}$ & $\mathrm{-19.6}\pm{0.2}$ &  &$\mathrm{38.0}^{+0.9}_{-1.0}$ & $\mathrm{27.5}^{+0.8}_{-0.9}$ & $\mathrm{-18.9}^{+0.8}_{-0.7}$ & $\mathrm{49.4}^{+0.7}_{-0.7}$ & $\mathrm{1.3}$ & $\mathrm{1.3}$ & $\mathrm{234.4}$ \\
\bottomrule
\end{tabular*}}
\par\smallskip
\parbox{\textwidth}{\footnotesize
{In our fitting results, uncertainties smaller than \(0.05\) in the tabulated units are omitted where applicable in all columns for which uncertainties are reported.}}
\end{table*}

\subsection{Bayesian inference of pulsar geometric parameters}
\label{sec:S34}

We infer the pulsar geometric parameters within a Bayesian framework. The
posterior probability distribution is
\begin{equation}
P(\boldsymbol{\theta}\mid D)
=
\frac{P(D\mid\boldsymbol{\theta})P(\boldsymbol{\theta})}{P(D)},
\label{eq:bayes}
\end{equation}
where
\(\boldsymbol{\theta}=\{\alpha,\beta,\phi,\psi\}\) denotes the RVM
parameter set and \(D\) represents the observed PA data.
The phase-dependent PA uncertainties \(\sigma_i\) are estimated following
the prescription of Naghizadeh-Khouei \& Clarke (1993; see
Section~\ref{sec:S22}).
Using these phase-dependent PA uncertainties, we adopt a Gaussian
likelihood for the residuals between the observed PAs and the RVM
predictions,
\begin{equation}
\ln \mathcal{L}(\boldsymbol{\theta}) =
-\frac{1}{2}
\sum_{i=1}^{N}
\left[
\frac{\left[\Delta\psi_i(\boldsymbol{\theta})\right]^2}{\sigma_i^2}
+ \ln\left(2\pi\sigma_i^2\right)
\right],
\label{eq:likelihood}
\end{equation}
where \(\Delta\psi_i(\boldsymbol{\theta})\) represents the PA residual
between the RVM prediction and the observed PA at the \(i\)th phase bin, with
the \(180^\circ\) ambiguity of PA measurements taken into account, \(\sigma_i\) is the
corresponding PA uncertainty, and \(N\) is the number of data points.
We adopt uniform priors for \(\alpha\) and \(\beta\) within their
physically allowed ranges, \(\alpha\in[0^\circ,180^\circ]\) and
\(\beta\in[-90^\circ,90^\circ]\), subject to
\(0^\circ\leq\zeta=\alpha+\beta\leq180^\circ\), and restrict
\(\phi,\psi\in[-90^\circ,90^\circ]\), avoiding equivalent solutions arising
from parameter periodicity and the \(180^\circ\) PA degeneracy.
Posterior sampling is performed
using the \texttt{bilby} package
\footnote{\url{https://bilby-dev.github.io/bilby}}
\citep{2019ApJS..241...27A}
with the dynamic nested-sampling algorithm \texttt{dynesty}
\footnote{\url{https://dynesty.readthedocs.io}}
\citep{2020MNRAS.493.3132S}. The stopping criterion is set to
\texttt{dlogz}=0.01.

The four-dimensional posterior can be curved, elongated, or
multimodal because of the strong, non-linear coupling between \(\alpha\) and
\(\beta\); this degeneracy becomes stronger when PA longitude coverage is
limited (Section~\ref{sec:S32}). In contrast, \(\phi\) and \(\psi\)
generally show weaker correlations than \(\alpha\) and \(\beta\). Their joint posterior in the
\((\phi,\psi)\) plane is typically more compact and approximately elliptical,
broadly resembling a bivariate Gaussian distribution. We
therefore use a two-step procedure: a two-dimensional kernel density estimate
(KDE; \citealt{silverman1986}) of the \((\phi,\psi)\) posterior defines the
representative \((\phi_0,\psi_0)\), after which these values are held fixed and
the KDE peak of the \((\alpha,\beta)\) posterior defines
\((\alpha_0,\beta_0)\). The four KDE-mode values are used as the representative
RVM parameters for subsequent analysis.
The \(\phi_0\) and \(\psi_0\) intervals are marginalized
first-stage credible intervals, whereas the \(\alpha\) and \(\beta\) intervals
are conditional second-stage credible intervals with \((\phi_0,\psi_0)\) fixed.
The latter exclude uncertainty propagation from covariance between the two
parameter pairs and are therefore not fully marginalized uncertainties.
Throughout this paper, quoted \(\alpha\) and \(\beta\) uncertainties refer to
these formal conditional credible intervals. For each parameter \(\theta\), we report the 95 per cent credible interval
\([\theta_{\rm lower},\theta_{\rm upper}]\) and define
\begin{equation}
\Delta\theta_-=\theta_0-\theta_{\rm lower},\qquad
\Delta\theta_+=\theta_{\rm upper}-\theta_0,
\label{eq:param_uncertainty}
\end{equation}
where \(\theta_0\) denotes the adopted KDE-mode estimate.

Finally, we use \(\chi^2_\nu\) to describe
the consistency between the representative RVM solution and the observed PA
curve:
\begin{equation}
\chi^2_\nu =
\frac{1}{N-k}
\sum_{i=1}^{N}
\left[
\frac{\Delta\psi_i(\boldsymbol{\theta}_0)}{\sigma_i}
\right]^2 ,
\label{eq:reduced_chi2}
\end{equation}
where \(N\) is the number of PA data points, \(k=4\) is the
number of fitted RVM parameters. We use \(\chi^2_\nu\) only as a
descriptive diagnostic of fit quality.

\begin{figure*}
    \centering
    \includegraphics[width=0.98\textwidth]{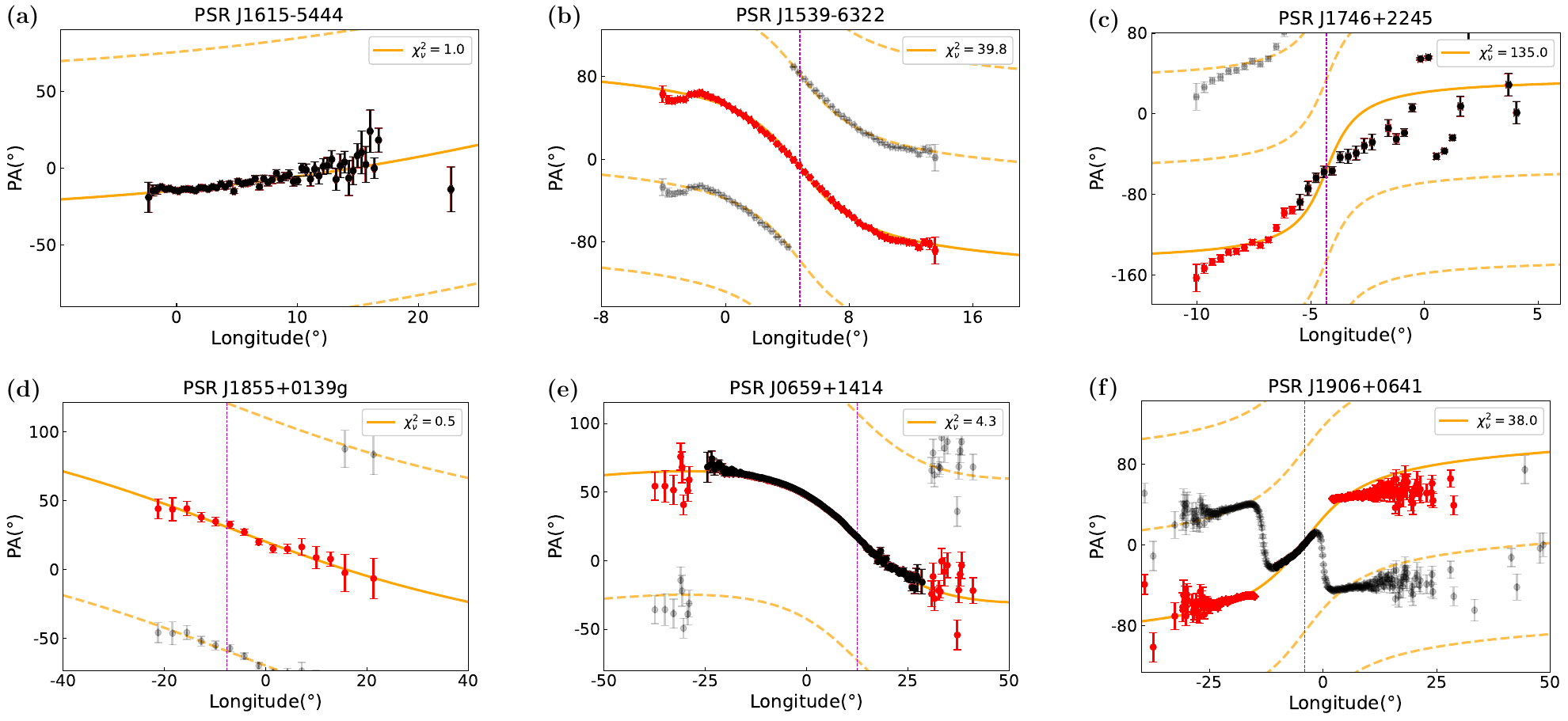}
\caption{Representative PA profiles for different RVM fitting outcomes:
large \(\phi_0\) uncertainty (a, d), extreme solutions (b, e), and non-RVM
pulsars (c, f). Upper row: TPAS; lower row: GPTS. The orange solid curve shows
the representative RVM curve corresponding to the KDE-mode parameter estimate;
orange dashed curves indicate solutions shifted by \(\pm n\times90^\circ\). Black points denote the original PAs; red points denote
$\pm n \times 90^\circ$-corrected PAs used in the fit; and semi-transparent
black points denote excluded PAs.}

\par\smallskip\noindent\textit{Alt text: Six position-angle profiles illustrating rejected or problematic RVM fits, including large inflection-phase uncertainty, extreme fitted geometries, and non-RVM behaviour.}
\label{fig:F2}
\end{figure*}

\subsection{Validation against earlier RVM fits}
\label{sec:S35}

We use the detailed RVM analysis of high-quality polarization
data by \citet{2001ApJ...553..341E} (hereafter EW01) as an external
consistency check on our fitting procedure. We re-analyse the same 10 pulsars
using the 1418-MHz EPN profiles. This is not intended as an exact reproduction
of EW01: our fits use only PAs associated with on-pulse linear polarization,
excluding the more uncertain off-pulse measurements, and we remove localized
PA intervals with clear departures from the RVM for PSRs~J0826+2637,
J0953+0755, J1543+0929, J1841+0912, and J1932+1059. Within these differences
in PA selection, the inferred \(\alpha\) and \(\beta\) values are broadly
comparable to those reported by EW01, although individual differences remain
(Table~\ref{tab:T2}).

The comparison also illustrates how PA longitude coverage and slope affect
the RVM constraints. The largest difference between the \(\alpha\) point estimates,
\(16.6^\circ\) for PSR~J1841+0912, occurs for a narrow polarized profile
(\(W_{\rm p}\approx8.5^\circ\)); our broad formal interval for this source
shows that its geometry is only weakly constrained. At the same profile width,
a steeper PA swing can provide a tighter constraint. J0304+1932 and
J0528+2200 both have \(W_{\rm p}=19.7^\circ\), but their total formal
conditional 95 per cent interval widths in \(\alpha\) are
\(24.8^\circ\) at \(|K|=17.9\) and \(16.2^\circ\) at \(|K|=34\),
respectively. Thus, the constraining power of an RVM fit depends on both the longitude range
sampled by the polarized profile and the steepness of the PA swing. For narrow
PA traverses, results obtained with different fitting methods can be unstable,
particularly for \(\alpha\).

\renewcommand{\arraystretch}{1.25}
\setlength{\tabcolsep}{5pt}
\begin{table*}
\centering
\small
\caption{Excluded pulsars in S1 and S2}
\begin{tabular}{@{}>{\centering\arraybackslash}p{0.153\textwidth}>{\centering\arraybackslash}p{0.085\textwidth}>{\centering\arraybackslash}p{0.085\textwidth}>{\raggedright\arraybackslash}p{0.476\textwidth}@{}}
\toprule
\textbf{Category} & \textbf{Sample} & \textbf{Number} & \textbf{PSRs} \\
\midrule
% -------- Non-RVM --------
\multirow{2}{*}{Non-RVM} 
& S1 & 12 
& \makecell[l]{
J0835$-$4510, J0922$+$0638, J1041$-$1942, J1148$-$5725, J1159$-$6409, \\
J1302$-$6350, J1539$-$4828, J1622$-$4950, J1746$+$2245, J1801$-$2920, \\
J1803$-$2137, J1927$+$2234
} \\
\cmidrule(lr){2-4}
& S2 & 3 & \makecell[l]{J1906$+$0641, J1916$+$0748, J2113$+$4644} \\
\midrule
% -------- Geometric degeneracy --------
\multirow{2}{*}{\makecell[c]{\(\alpha<5^\circ\) or \(\alpha>175^\circ\)\\and \(|\beta|<1^\circ\)}}
& S1 & 19 
& \makecell[l]{
J0304$+$1932, J0742$-$2822, J1048$-$5832, J1326$-$6700, J1507$-$4352, \\
J1539$-$6322, J1559$-$4438, J1605$-$5257, J1703$-$3241, J1709$-$1640, \\
J1722$-$3207, J1733$-$3716, J1740$+$1311, J1740$-$3015, J1748$-$1300, \\
J1912$+$2104, J1918$+$1444, J2139$+$2242, J2215$+$1538
} \\
\cmidrule(lr){2-4}
& S2 & 18 
& \makecell[l]{
J0454$+$5543, J0631$+$1036, J0659$+$1414, J0944$+$4106, J1843$-$0000, \\
J1913$+$3732, J1915$+$1647, J1918$+$1444, J1922$+$1733, J1922$+$2018, \\
J1923$+$4243, J1926$+$1434, J1927$+$1856, J1938$+$14A, J1939$+$2449, \\
J2018$+$2839, J2027$+$4557, J2030$+$2228
} \\
\midrule
% -------- Phase offset --------
\multirow{2}{*}{\makecell[c]{\(\max\{\Delta\phi_{0,-},\)\\[-1pt]
\(\Delta\phi_{0,+}\}\geq30^\circ\)}} 
& S1& 6 
& \makecell[l]{
J0943$+$1631, J1132$-$4700, J1252$-$6314, J1615$-$5444, J1623$-$4949, \\
J1635$-$4944
} \\
\cmidrule(lr){2-4}
& S2 & 3 & \makecell[l]{J1855$+$0139g, J1858$+$0310g, J1901$+$0621} \\
\midrule

\textbf{Total excluded} & S1(S2) & 37(24) & \\
\bottomrule
\end{tabular}
\label{tab:T3-exclusions}
\end{table*}

\section{RVM Fit Results and Cross-telescope Reproducibility}
\label{sec:S4}

\subsection{Selection of RVM solutions}

Following the uniform procedure described in Section~\ref{sec:S34}, we
attempted RVM fits to 581 polarization profiles. Starting from the samples of
\citet{2023MNRAS.520.4801J} and \citet{2023RAA....23j4002W}, we applied
additional selection criteria; examples of rejected and retained fits are
shown in Fig.~\ref{fig:F2}. First, after correcting PA discontinuities associated with OPM transitions using $\pm n\times90^\circ$ adjustments, we visually inspected the resulting PA traverses. Localized pulse-longitude intervals showing clear departures from the adopted PA traverse were masked only when these deviations could not be reconciled by an OPM correction, while the remaining PA points were retained for fitting. Sources with remaining systematic PA deviations were excluded, such as PSRs~J1746+2245 and J1906+0641. In addition, PA curves with poor RVM fits ($\chi^2_\nu > 10^3$) were classified as non-RVM. For example, the RVM fit to PSR~J0835$-$4510 has $\chi^2_\nu \simeq 12758$. Second, as
discussed in Section~\ref{sec:S33}, a small number of apparently
smooth RVM-like PA curves yield geometrically extreme solutions. We exclude
solutions satisfying \((\alpha<5^\circ\ \mathrm{or}\ \alpha>175^\circ)\) and
\(|\beta|<1^\circ\). The resulting 19 S1 and 18 S2 cases, including
PSRs~J1539$-$6322, J1507$-$4352, J0659+1414, and J1918+1444, are listed in
Table~\ref{tab:T3-exclusions}. To retain only fits with a well-localized \rev{inflection-point phase}, we require both the
upper and lower uncertainties of \(\phi_0\) to be smaller than \(30^\circ\).
This is a fit-quality criterion rather than a physical division. Fits for
which either uncertainty exceeds this threshold are excluded, such as
PSRs~J1615$-$5444 and J1855+0139g.

After applying these criteria, we retained 374 observations from S1 and 146
from S2. The selected subsets are hereafter referred to as the TPA selected sample (TPAS) and the FAST GPPS-and-targeted selected sample (GPTS), respectively. The combined sample contains 520 polarization observations of
480 unique pulsars, including 40 sources observed by both telescopes. The two parent samples contain 47 pulsars in common. After the adopted RVM-selection criteria are applied, 40 retain acceptable solutions in both datasets and enter the paired cross-telescope comparison. Of the remaining seven common sources, six are retained in TPAS but excluded from GPTS by the extreme-geometry criterion (defined as $(\alpha < 5^\circ$ or $\alpha > 175^\circ$) and $|\beta| < 1^\circ$), while PSR~J1918+1444 is excluded from both samples by the same criterion. The source-by-source reproducibility analysis is therefore conditional on obtaining a retained RVM solution in both datasets. Examples
of retained fits, including PSRs~J0821$-$4221 and J1943$-$1237, are shown in
Appendix~{\ref{app:rvmfits}} (Fig.~{\ref{fig:FA1}}). The derived quantities, including
\(W_{3\sigma}\), polarization fractions, and fitted geometric parameters, are
listed in Table~{\ref{tab:catalog}} and used for the statistical analyses in
Section~\ref{sec:S6}.

\subsection{OPMs, PA bridges, and elevated \(\chi^2_\nu\)}
\label{sec:S42}

Orthogonal polarization modes (OPMs) are common in pulsar radio emission and
are typically identified by abrupt $\sim90^\circ$ PA jumps
\citep{1975PASA....2..334M}. They are generally interpreted as two
approximately orthogonal polarization eigenmodes propagating through the
pulsar magnetosphere
\citep[e.g.,][]{1986ApJ...302..120A}.
Phase- or frequency-dependent changes in their relative intensities can
produce \rev{switches in OPM dominance} or two nearly orthogonal PA branches
\citep[e.g.,][]{1980ApJS...42..143B,1984ApJS...55..247S}. Among the 480 unique pulsars in our RVM-selected sample,
100 (20.8 per cent) show clear $\sim90^\circ$ OPM jumps, comprising 68 single-jump,
29 double-jump, and 3 multiple-jump (three or more jumps) cases. Because
several sources were observed by both telescopes, these correspond to 108
polarization observations: 69/374 (18.4 per cent) in TPAS and 39/146 (26.7 per cent) in
GPTS. The classifications are listed in Table~{\ref{tab:catalog}}, column~(15).

\begin{figure*}
\centering
\includegraphics[width=0.98\textwidth,height=0.85\textheight,keepaspectratio]{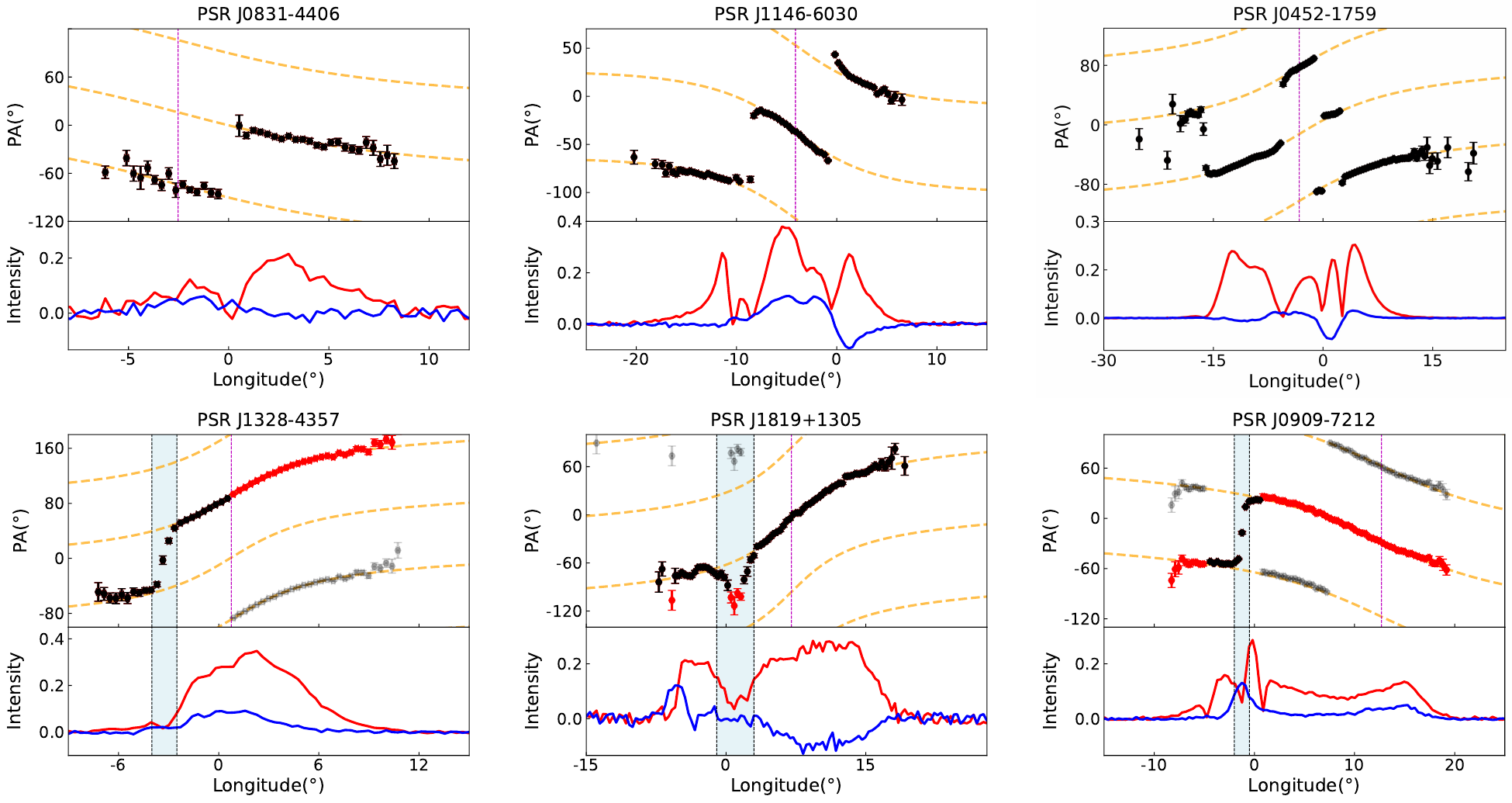}
\caption{Representative polarization profiles of selected TPAS pulsars, showing typical OPM behaviour: canonical $90^\circ$ PA jumps in the upper row and non-orthogonal transitions with prominent PA bridges (lower row, light-blue regions). In each panel, the upper subpanel shows the PA distribution and RVM fit, while the lower subpanel shows the linear-polarization ($L$, red) and circular-polarization ($V$, blue) profiles.}
\par\smallskip\noindent\textit{Alt text: Six polarization profiles from the Thousand-Pulsar Array. The upper row shows near-orthogonal 90-degree position-angle jumps; the lower row shows non-orthogonal bridges. Each panel includes position angles and linear and circular polarization profiles.}
\label{fig:F3}
\end{figure*}

\begin{figure*}
\centering
\includegraphics[width=0.98\textwidth, height=0.52\textwidth]{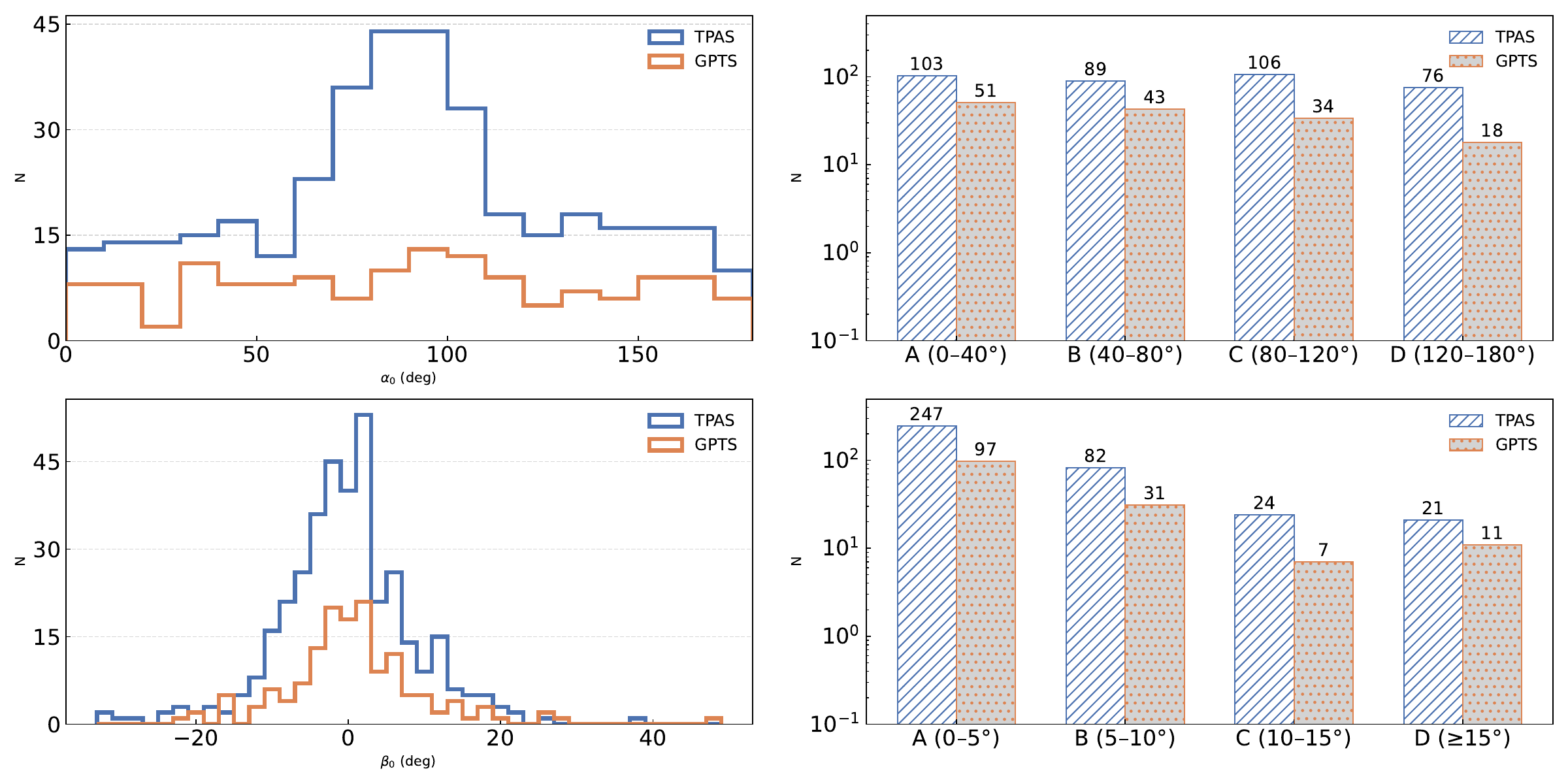}
\caption{Distributions of the fitted $\alpha_0$ and $\beta_0$, with {total widths of the formal conditional 95 per cent credible intervals}
$\Delta\alpha=\Delta\alpha_{+}+\Delta\alpha_{-}$ and $\Delta\beta=\Delta\beta_{+}+\Delta\beta_{-}$.
The left panels show the distributions of fitted $\alpha_0$ (top; bin width
$10^{\circ}$) and $\beta_0$ (bottom; bin width $2^{\circ}$). The right panels
show the numbers of sources grouped by total uncertainty: for $\Delta\alpha$,
A ($0^{\circ}$--$40^{\circ}$), B ($40^{\circ}$--$80^{\circ}$), C
($80^{\circ}$--$120^{\circ}$), and D ($120^{\circ}$--$180^{\circ}$); for
$\Delta\beta$, A ($0^{\circ}$--$5^{\circ}$), B ($5^{\circ}$--$10^{\circ}$), C
($10^{\circ}$--$15^{\circ}$), and D ($\geq15^{\circ}$).}
\par\smallskip\noindent\textit{Alt text: Left panels show histograms of fitted \rev{magnetic inclination angle \(\alpha\)} and \rev{impact angle \(\beta\)} values for the two samples. Right panels show the number and fraction of sources grouped by their total uncertainties.}
\label{fig:F4}
\end{figure*}

Fig.~\ref{fig:F3} illustrates both types of behaviour: the upper row shows
the usual $\sim90^\circ$ OPM transitions occurring over narrow longitude
intervals, whereas the lower row displays broad, non-orthogonal transitions
between the two modal branches. The light-blue shaded regions in Fig.~\ref{fig:F3} mark the longitude intervals spanned by these PA transitions; we denote each interval by $\mathcal{B}$. These transitions are referred to as PA bridges.
Despite these PA deviations, the underlying RVM traverse remains
identifiable from the overall PA swing in the bridge sources, allowing their
RVM geometries to be constrained.
However, caution is needed when physically interpreting these structures in pulse-longitude--PA diagrams, because mapping polarization-state evolution onto this plane can produce apparent complexity \citep{2020MNRAS.495L.118D}.
A purely incoherent superposition of two strictly orthogonal modes would generally keep
the PA near one modal branch. Only when the two modal intensities
are nearly equal would the linear polarization drop and the PA become ill-defined.
Therefore, the simplest picture of incoherent and strictly orthogonal
modes cannot account for intermediate PAs that retain significant linear polarization.

One possible interpretation is a partially coherent superposition of two
orthogonally polarized modes \citep{2023MNRAS.525..840O}. We use this model
solely to organize qualitative polarization signatures; we do not attempt to
infer the \rev{coherence fraction \(C\)} or \rev{mode phase offset \(\eta\)} for individual sources.
Its elementary form describes a local, narrow-band mode superposition, whereas
the integrated profiles analysed here result from averaging over both time and
broad observing bands. We therefore express the
Stokes parameters in a local basis aligned with the fitted \rev{RVM curve}, with the
$+Q_m$ axis defined by $\psi_{\rm RVM}(\phi)$ and the orthogonal OPM branch
along $-Q_m$.
In this basis, $U_m$ measures the linear-polarization component transverse
to the two modal branches, while $V_m$ is unchanged by the rotation.
In the underlying narrow-band model, let \rev{$R$ denote the mode strength ratio}
relative to the mode associated with $\psi_{\rm RVM}$. For the simplest case
in which the two orthogonal modes are initially linearly polarized, the model
Stokes parameters can then be written as
\begin{subequations}
\begin{align}
I_m &= \left[(1-C)^2+C^2\right](1+R), \\
Q_m &= \left[(1-C)^2+C^2\right](1-R), \\
U_m &= 2\sqrt{R}\,C^2\cos\eta, \\
V_m &= 2\sqrt{R}\,C^2\sin\eta ,
\end{align}
\label{eq:stokes_two_mode}
\end{subequations}
where \rev{\(C\), \(\eta\), and \(R\)} characterize the orthogonal mode relative to the
RVM-aligned branch. Since we label the RVM-aligned mode by
geometry, not by brightness, $R$ is not restricted to be less than 1; \rev{$R=1$
corresponds to equal mode strengths, and crossing $R=1$ marks a change in
OPM dominance}. Thus, $Q_m$ represents the \rev{mode-strength imbalance},
whereas $U_m$ and $V_m$ are coherent cross terms. For longitude bins with
measurable linear polarization, the PA offset relative to the \rev{RVM curve} is
\begin{equation}
\Delta\psi_m(\phi)
=
\frac{1}{2}\operatorname{atan2}
\left[U_m(\phi),Q_m(\phi)\right]
\quad (\bmod\ \pi).
\label{eq:delta_two_mode}
\end{equation}
For each bridge, $\mathcal{B}$ denotes the longitude range over which the PA
departs continuously from the ordinary OPM branches; outside $\mathcal{B}$, it lies
near one of the branches separated by $\pi/2$. A PA bridge can arise when
\rev{\(R\)} evolves through unity while the transverse
coherent term remains appreciable, with $C^2|\cos\eta|$ not strongly
suppressed. For $R\ll1$ and $R\gg1$, the PA remains close to the RVM-aligned
and orthogonal branches, respectively; intermediate PA offsets are
consequently expected chiefly as $R$ evolves through unity. Within this
linear-mode parametrization, $V_m\propto\sin\eta$, so \rev{\(\eta\)}
can also generate circular polarization. PA bridges and circular-polarization
changes can therefore occur together, although neither necessarily implies
the other.

Fig.~\ref{fig:F3} illustrates this diversity. PSRs~J1328$-$4357 and
J1819$+$1305 exhibit PA bridges with little \rev{enhancement in circular polarization}, whereas
J0909$-$7212 displays enhanced circular polarization near the bridge. Within
the partially coherent two-mode picture, the latter is qualitatively
consistent with finite $V_m$ and a non-zero \rev{\(\eta\)}. Similar features are
seen in several sources (e.g., PSRs~J2111$+$2106 and J1923$+$1706), where
rapid PA variations are accompanied by a reduction in linear polarization and
enhanced circular polarization. Such phase-dependent complexity may complicate the identification of the underlying RVM traverse and, if
unrecognized, may affect the inferred RVM geometry. These irregular PA
variations may also be influenced by overlapping emission components,
generalized Faraday rotation
\citep[e.g.,][]{2024NatAs...8..606L}, cyclotron absorption
\citep{2006MNRAS.366.1539P}, and interstellar scattering
\citep{2009MNRAS.392L..60K}, all of which can modify the observed PA
traverse and, particularly at high signal-to-noise ratios, contribute to elevated RVM \(\chi^2_\nu\) values in
column~(16) of Table~{\ref{tab:catalog}}.

\begin{figure}
\centering
\includegraphics[width=\linewidth, height=0.38\textwidth, keepaspectratio]{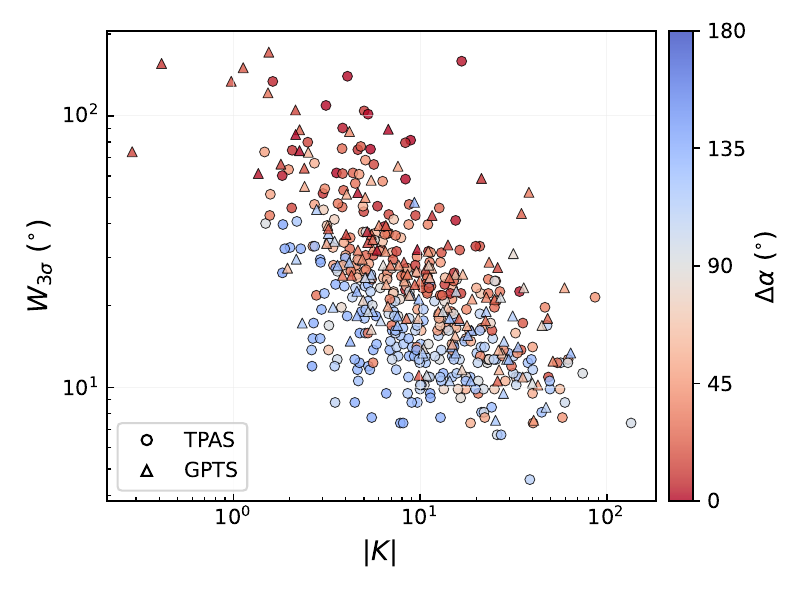}
\caption{Pulse width $W_{3\sigma}$ as a function of \rev{\(|K|\)} for pulsars in the TPAS (circles) and GPTS (triangles). Points are colour-coded according to $\Delta\alpha$.}
\par\smallskip\noindent\textit{Alt text: Scatter plot of pulse width versus \rev{\(|K|\)} for the TPAS and GPTS selected pulsars. Point colour encodes the uncertainty in \rev{\(\alpha\)}.}
\label{fig:F5}
\end{figure}

\begin{table*}
\centering
\caption{Summary of the two-telescope comparison for the 40 common pulsars.}
\label{tab:T4}
\setlength{\tabcolsep}{12pt}
\renewcommand{\arraystretch}{1.15}
\begin{tabular*}{0.85\textwidth}{@{\extracolsep{\fill}}lcccccc}
\hline
Difference &
$N(R_x<1)$ &
$N(R_x<2)$ &
$N(R_x<3)$ &
Median &
Mean &
RMS \\
\hline
$\Delta\alpha$ &
32/40 (80.0\%) &
35/40 (87.5\%) &
38/40 (95.0\%) &
$18.1^\circ$ &
$26.0^\circ$ &
$34.4^\circ$ \\
$\Delta\beta_{\rm abs}$ &
30/40 (75.0\%) &
36/40 (90.0\%) &
38/40 (95.0\%) &
$0.57^\circ$ &
$1.98^\circ$ &
$3.50^\circ$ \\
$\Delta|K|$ &
22/40 (55.0\%) &
30/40 (75.0\%) &
32/40 (80.0\%) &
0.54 &
2.39 &
6.07 \\
\hline
\end{tabular*}

\vspace{1ex}
\begin{minipage}{0.8\textwidth}
\textit{Note.} Median, mean, and RMS are computed from the absolute paired
differences in \(\alpha\), \(|\beta|\), and \(|K|\).
\end{minipage}
\end{table*}

\subsection{Constraints on \texorpdfstring{\(\alpha\)}{alpha} and \texorpdfstring{\(\beta\)}{beta}}
\label{sec:S51}

The distributions of the fitted \(\alpha_0\) and \(\beta_0\), together with
their uncertainties, are shown in Fig.~\ref{fig:F4}. The TPAS and GPTS
samples show similar overall trends. The representative RVM estimates of
\(\alpha\) span nearly the full allowed range, \(0^\circ\)--\(180^\circ\), but
are generally weakly constrained: only 34.9 per cent of GPTS observations and 27.5 per cent of
TPAS observations have \(\Delta\alpha<40^\circ\). In
contrast, \(\beta\) is concentrated within \(|\beta|<30^\circ\) and is better
constrained, with 87.9 per cent of observations having \(\Delta\beta<10^\circ\),
mostly below \(5^\circ\). Thus, within the adopted conditional
RVM inference, the \rev{impact angle \(\beta\)} is generally more tightly constrained than
the \rev{magnetic inclination angle \(\alpha\)}. This difference reflects the dependence of
RVM constraints on PA coverage and \rev{PA gradient} (Section~\ref{sec:S32}). Since
\(W_{3\sigma}\) provides only an approximate indication of the available PA longitude coverage,
Fig.~\ref{fig:F5} suggests that wider profiles and larger \(|K|\) tend to be associated with
tighter constraints on \(\alpha\). The remaining scatter may reflect source-to-source differences
between the total-intensity width and the actual usable PA coverage, as well as PA signal-to-noise
and profile complexity.

The representative estimates show a concentration of \(\alpha\) near
\(90^\circ\), most prominently in TPAS; its differing prominence between the
samples may reflect PA coverage, signal-to-noise distributions, and sample
composition. This feature should not be interpreted as an intrinsic
inclination distribution. Although isotropic magnetic-axis orientations have
\(p(\alpha)\propto\sin\alpha\), the fitted distribution is additionally shaped
by \(\alpha\)--\(\beta\) degeneracy
\citep{2015MNRAS.446.3367R}, limited longitude coverage,
observational selection, and the procedure used to define representative
solutions. With limited PA coverage, the \rev{measured \(|K|\) constrains a combination}
of \(\alpha\) and \(\beta\), rather than the two angles separately; near
\(\alpha=90^\circ\), \(\sin\alpha\) is also weakly sensitive to \(\alpha\).
The observed concentration therefore provides neither evidence for a preferred
intrinsic inclination nor a basis for inferring age-dependent inclination
evolution.

\subsection{Cross-telescope reproducibility of RVM parameters}
\label{sec:S52}

Of the 47 pulsars common to the two parent samples, 40 retain RVM solutions
that satisfy the adopted selection criteria in both TPAS and GPTS. These
40 sources enable a direct assessment of the reproducibility of RVM-derived
parameters between the two separately acquired polarization datasets. For each source, we define the paired
differences \(\Delta\alpha=\alpha_{\rm TPAS}-\alpha_{\rm GPTS}\) and
\(\Delta\beta_{\rm abs}=|\beta_{\rm TPAS}|-|\beta_{\rm GPTS}|\). We compare
\(|\beta|\) rather than signed \(\beta\), because the impact-angle magnitude
is the quantity adopted in the population analysis. The normalized difference
\(R_x=|\Delta x|/\delta_{\Delta x,0}\) is used as a descriptive measure of
the relative deviation between the two representative solutions, where
\(\delta_{\Delta x,0}\) denotes the lower propagated half-width for
\(\Delta x>0\) and the upper half-width for \(\Delta x<0\); the asymmetric
uncertainty propagation uses these one-sided interval widths. For quantities
taken in absolute value (\(|\beta|\) and \(|K|\)), if the representative value
is negative, its sign is reversed and the upper and lower uncertainties are
exchanged. Here, \(R_x\) is a normalized comparison metric rather than a
measure of statistical significance.

Table~\ref{tab:T4} shows that cross-telescope reproducibility is parameter
dependent. Although 32 of 40 sources have \(R_x<1\) for \(\alpha\), its median
absolute difference is \(18.1^\circ\) and its rank correlation is only moderate
(\(\rho_{\rm S}=0.66\)); the high \(R_x<1\) fraction mainly reflects broad
conditional intervals. Both \(\alpha\) and \(|\beta|\) have 38/40 sources with
\(R_x<3\), but \(|\beta|\) shows smaller absolute differences (median
\(0.57^\circ\)) and better rank correlation (\(\rho_{\rm S}=0.76\)). The
strongest rank correlation is found for \(|K|\) (\(\rho_{\rm S}=0.91\)).
Its lower \(R_x<1\) fraction (22/40) reflects its generally smaller conditional
uncertainties, which make \(R_x\) sensitive to modest absolute differences.
Paired Wilcoxon signed-rank tests provide no evidence for systematic paired
offsets between the two datasets
(\(p=0.85\), \(0.25\), and \(0.91\) for \(\alpha\), \(|\beta|\), and
\(|K|\), respectively). Thus, \(|K|\) has the strongest rank correlation,
\(|\beta|\) shows small cross-telescope angular differences, and \(\alpha\)
remains most affected by RVM degeneracy.

\section{Empirical Population Trends}
\label{sec:S6}

Previous large-sample RVM studies analysed
the two parent polarization samples separately, using different fitting
strategies and uncertainty definitions to investigate RVM applicability and
geometry estimation \citep{2023MNRAS.520.4801J,2023RAA....23j4002W}. Here, we
combine the TPAS and GPTS samples, analysed and filtered using common
downstream criteria, into a joint set of
source-by-source RVM geometry estimates spanning a broad range of pulsar and
viewing-geometry parameters. We compare the consistency and statistical
strengths of relations in the two samples and use the combined sample to
examine population-level statistical relations between RVM-derived quantities
and pulsar properties. Their physical interpretation nevertheless requires
caution because of intrinsic parameter degeneracies and observational
selection effects.
This section focuses on these empirical statistical relations; their physical
origins are considered below in the context of RVM parameter degeneracy and
sample selection.

\subsection{Beam structure of pulsar radio emission}
\label{sec:S55}

\begin{figure*}
\centering
\hspace*{-1cm}
\includegraphics[width=0.95\textwidth,height=0.640\textheight,keepaspectratio]
{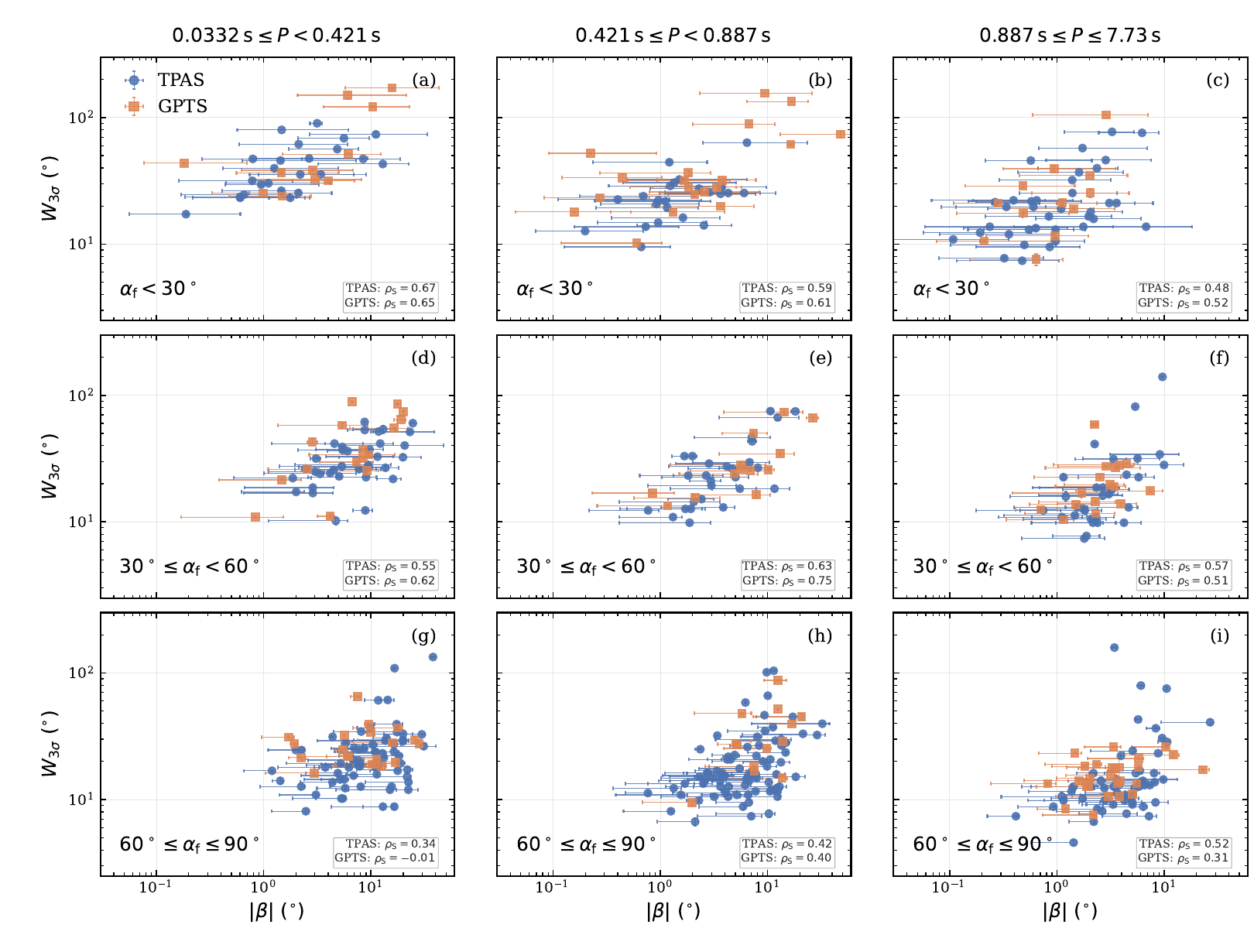}
\caption{Pulse width $W_{3\sigma}$ versus \rev{\(|\beta|\)}
for the RVM-selected TPAS (circles) and GPTS (squares) observations.
Panels are arranged by tertiles of the pooled TPAS--GPTS spin-period
distribution (left to right) and by folded 
\(\alpha_{\rm f}\equiv\min(\alpha,180^\circ-\alpha)\) (top to
bottom): (a--c) $\alpha_{\rm f}<30^\circ$, (d--f)
$30^\circ\leq\alpha_{\rm f}<60^\circ$, and (g--i)
$60^\circ\leq\alpha_{\rm f}\leq90^\circ$. The period intervals are given above
the top row. Error bars indicate the quoted uncertainties in both $|\beta|$
and $W_{3\sigma}$. The panel-specific Spearman rank coefficients
$\rho_{\rm S}$ are shown in the lower-right corner of each panel.}
\par\smallskip\noindent{\textit{Alt text: Nine log--log scatter plots show pulse width $W_{3\sigma}$ versus \rev{\(|\beta|\)}, arranged in three spin-period tertiles from left to right and three folded-inclination intervals from top to bottom. Blue circles represent TPAS observations and orange squares represent GPTS observations; horizontal and vertical error bars show their uncertainties. Most panels show a positive within-panel association, summarized by Spearman coefficients in the lower-right corners; the GPTS coefficient is near zero only in panel (g).}}
\label{fig:F6}
\end{figure*}

\begin{figure*}
\centering
  \hspace*{-0.3cm}
  \includegraphics[width=0.99\textwidth]{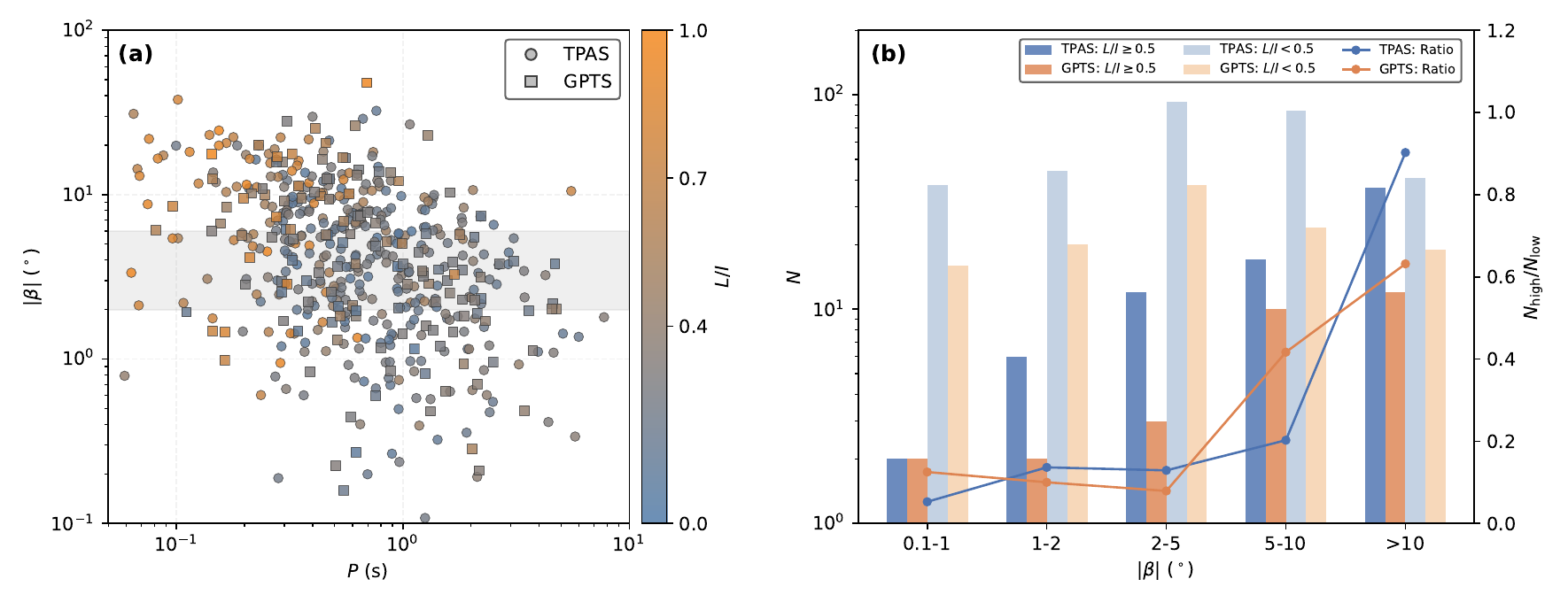}
\caption{
{(a)} Distribution of the TPAS and GPTS pulsars in the $|\beta|$--$P$ parameter space, where the blue--orange colour scale represents the linear polarization fraction $L/I$. Circles and squares denote the TPAS and GPTS samples, respectively. The grey band marks \(2^\circ\leq|\beta|<6^\circ\), used for the conditional period--polarization comparison.
{(b)} Pulsar counts in $|\beta|$ bins, separated at $L/I=0.5$. Blue and orange bars denote TPAS and GPTS, respectively; darker and lighter shades denote \(L/I\geq0.5\) and \(L/I<0.5\). Solid curves show \(N_{\rm high}/N_{\rm low}\). The binned ratios in panel (b) are descriptive and are not used as the primary statistical test of the polarization--geometry relation.
}
\par\smallskip\noindent\textit{Alt text: Panel (a), \rev{impact angle \(\beta\)} versus spin period with colour encoding the linear-polarization fraction; circles denote TPAS and squares denote GPTS. A grey band marks the \rev{impact-angle \(|\beta|\) range} from 2 to 6 degrees. Panel (b), bar charts show counts above and below a linear-polarization fraction of 0.5 in \rev{impact-angle \(|\beta|\) bins}, with their ratio overlaid.}
\label{fig:F7}
\end{figure*}

The beam structure of pulsar radio emission remains uncertain.
Three representative geometries are commonly discussed: the core--cone
\citep{1983ApJ...274..333R}, patchy-beam
\citep{1988MNRAS.234..477L}, and fan-beam models
\citep{2014ApJ...789...73W}. They predict different
width--geometry relations. For a fixed conical beam, the core--cone picture
predicts a decreasing width with increasing \(|\beta|\), because the line of
sight traverses a shorter chord. In the patchy-beam picture, stochastic
emitting patches within an overall emission window need not produce a monotonic
width--\(|\beta|\) relation and can instead yield substantial scatter set by
the underlying beam geometry. In contrast, a radially extended fan beam
naturally yields a positive width--\(|\beta|\) relation because sightlines
with larger \(|\beta|\) intercept a longer radial cross-section of the emitting region.

Using the RVM solutions retained in Section~\ref{sec:S4}, we examine the relation between \(W_{3\sigma}\) and the inferred \(|\beta|\). Earlier fan-beam studies examined this trend in smaller samples \citep{2014ApJ...789...73W,2026MNRAS.546ag164D}, and analogous behaviour was reported for seven of eight interpulse pulsars \citep{2025ApJ...983..179S}. Our larger joint sample, dominated by non-interpulse pulsars, enables separate tests in TPAS and GPTS over a broader range of viewing geometries.

Using the representative RVM estimates, the Spearman rank correlation is positive in both samples: \(\rho_{\rm S}=0.301\) (\(p=2.8\times10^{-9}\), \(N=374\)) for TPAS and \(\rho_{\rm S}=0.450\) (\(p=1.2\times10^{-8}\), \(N=146\)) for GPTS. These coefficients characterize the retained sample and should be interpreted within the adopted RVM-selection framework. They indicate only an association between width and \(|\beta|\) in the sample, not a direct causal relationship -- broader polarization longitude coverage also improves the RVM geometry constraint and may affect source selection. Fig.~\ref{fig:F6} provides a descriptive consistency check by dividing the 520 observations into period tertiles and three folded-inclination intervals, \(\alpha_{\rm f}\equiv\min(\alpha,180^\circ-\alpha)\). Because many individual \(\alpha\) estimates are weakly constrained, this stratification is based only on the KDE-mode values. It tests whether the width--$|\beta|$ association persists within individual spin-period tertiles, rather than arising from pooling pulsars with different spin periods, and whether it is restricted to a particular inclination range. The Spearman coefficients for each subpanel are shown in the lower-right corner. For TPAS, all nine are positive (\(0.34\leq\rho_{\rm S}\leq0.67\), each with \(p<0.006\)). For GPTS, eight of nine coefficients are positive (\(0.31\leq\rho_{\rm S}\leq0.75\)), but only five panels have \(p<0.05\) (\(N=11\)--26), partly because of their smaller sample sizes. The sole negative coefficient is found for GPTS in panel (g) of Fig.~\ref{fig:F6}, with \(\rho_{\rm S}=-0.01\) (\(p=0.97\)). When period bins are pooled within the three \(\alpha_{\rm f}\) intervals, the correlation coefficients are 0.583, 0.680, and 0.499 for TPAS, and 0.627, 0.705, and 0.542 for GPTS, all six with \(p<10^{-5}\). Thus, the positive width--\(|\beta|\) association persists across the period and folded-inclination strata in both samples. It is therefore not explained solely by period mixing or confined to a particular inclination range, although the smaller GPTS panels provide less precise individual tests.

It is instructive to compare the observed positive correlation with the simplest fixed circular cone. This geometry is the simplest representation of the core--cone picture and has been widely adopted in earlier studies. In the small-angle approximation, the line-of-sight geometry gives \citep{2025RAA....25k5021T}
\begin{equation}
\theta_{\rm obs}^{2}\simeq \sin^{2}\alpha\,\phi^{2}+\beta^{2},
\label{eq:fixed_cone_chord}
\end{equation}
where \(\theta_{\rm obs}\) is the angular separation between the line of sight and the magnetic axis, \(\phi\) is measured from the closest approach, and all angular quantities are in radians. For a cone of fixed angular radius \(\rho\), emission is visible only while \(\theta_{\rm obs}\lesssim\rho\). For \(|\beta|<\rho\), this gives
\begin{equation}
|\phi_{\max}|\simeq
\frac{\sqrt{\rho^{2}-\beta^{2}}}{|\sin\alpha|}.
\label{eq:fixed_cone_extent}
\end{equation}
At fixed \(\rho\) and \(\alpha\), the pulse width decreases as \(|\beta|\) increases. The positive correlation observed here is therefore opposite in sign to this expectation.

The observed relation is compatible with radially or azimuthally extended emission, including fan geometries, where sightlines with larger \(|\beta|\) traverse a broader portion of the emitting region. This is consistent with the positive width--\(|\beta|\) relation expected in fan-beam models (e.g., \citealt{2014ApJ...789...73W}), but does not uniquely determine the underlying beam morphology. Extended conal emission, patchy emissivity \citep[e.g.,][]{2007MNRAS.380.1678K}, sensitivity-dependent \(W_{3\sigma}\) measurements, and RVM-related selection effects may also contribute. For example, if an extended cone has emissivity that decreases with height, sightlines with larger \(|\beta|\) may sample emission at higher altitudes \citep{2025RAA....25k5021T}, mimicking a positive correlation. Similarly, sensitivity thresholds that truncate faint profile components could bias the detection of wider profiles at larger \(|\beta|\). This trend does not rule out general core--cone emission geometries, but disfavours the simple fixed-cone interpretation.

\subsection{Linear polarization, viewing geometry, and magnetospheric propagation}
\label{sec:S56}

Within the magnetic dipole framework \citep{1969ApJ...157..869G}, the size of
the open-field-line region is closely related to the pulsar spin period \(P\).
At a radial distance \(r\), the half-opening angle of the last open magnetic
field line can be approximated as \citep{2001ApJ...555...31G}
{\color{black}
\begin{equation}
\rho_{\rm open}(r)\simeq
\frac{3}{2}
\left(\frac{r}{R_{\rm LC}}\right)^{1/2}
=
\frac{3}{2}
\left(\frac{2\pi r}{cP}\right)^{1/2},
\label{eq:rho_open}
\end{equation}
}
where \(R_{\rm LC}=cP/(2\pi)\) is the light-cylinder radius, and
\(\rho_{\rm open}\) is expressed in radians. Here \(r\) denotes the radial
distance from the stellar centre, and the dipolar approximation applies when
\(r\ll R_{\rm LC}\). At a fixed emission height, the beam half-opening angle decreases with increasing
spin period, so short-period pulsars are expected to have larger
open-field-line regions and wider emission beams
\citep[e.g.,][]{1993ApJ...405..285R}.

The impact angle \(\beta\) represents the angular separation between the
magnetic axis and the line of sight at the closest approach
\citep{1969ApL.....3..225R}. Small values of \(|\beta|\) correspond to
sightlines passing close to the magnetic axis, whereas larger values of
\(|\beta|\) sample regions farther from the magnetic axis and potentially
closer to the outer open-field-line region
\citep[e.g.,][]{1984A&A...132..312G,2002ApJ...577..322M}. If the beam expands
transversely with emission altitude, larger \(|\beta|\) may, in some
geometries, be associated with radiation from outer field lines or higher
emission altitudes \citep{2001ApJ...555...31G,2025RAA....25k5021T}. However, \(|\beta|\) alone does not uniquely determine
the emission height; a geometric estimate also requires
the pulse width to constrain the beam opening angle and
an assumed magnetic-field geometry to relate that angle
to altitude {\citep{1997MNRAS.288..631K,2009MNRAS.393.1617K}}.

Fig.~\ref{fig:F7}(a) shows the TPAS and GPTS samples in the
\(|\beta|\)--\(P\) plane. The scarcity of long-period pulsars at large
\(|\beta|\) is consistent with the approximate visibility condition
\(|\beta|\lesssim\rho_{\rm open}(r)\) implied by
equation~\ref{eq:rho_open} \citep[see also][]{1984A&A...132..312G}. At a fixed
emission height, the open-field-line region narrows as \(P\) increases, making large-\(|\beta|\)
sightlines less likely to intersect the radio-emitting region in
long-period pulsars.

\begin{figure*}
\centering
\includegraphics[width=0.95\textwidth]{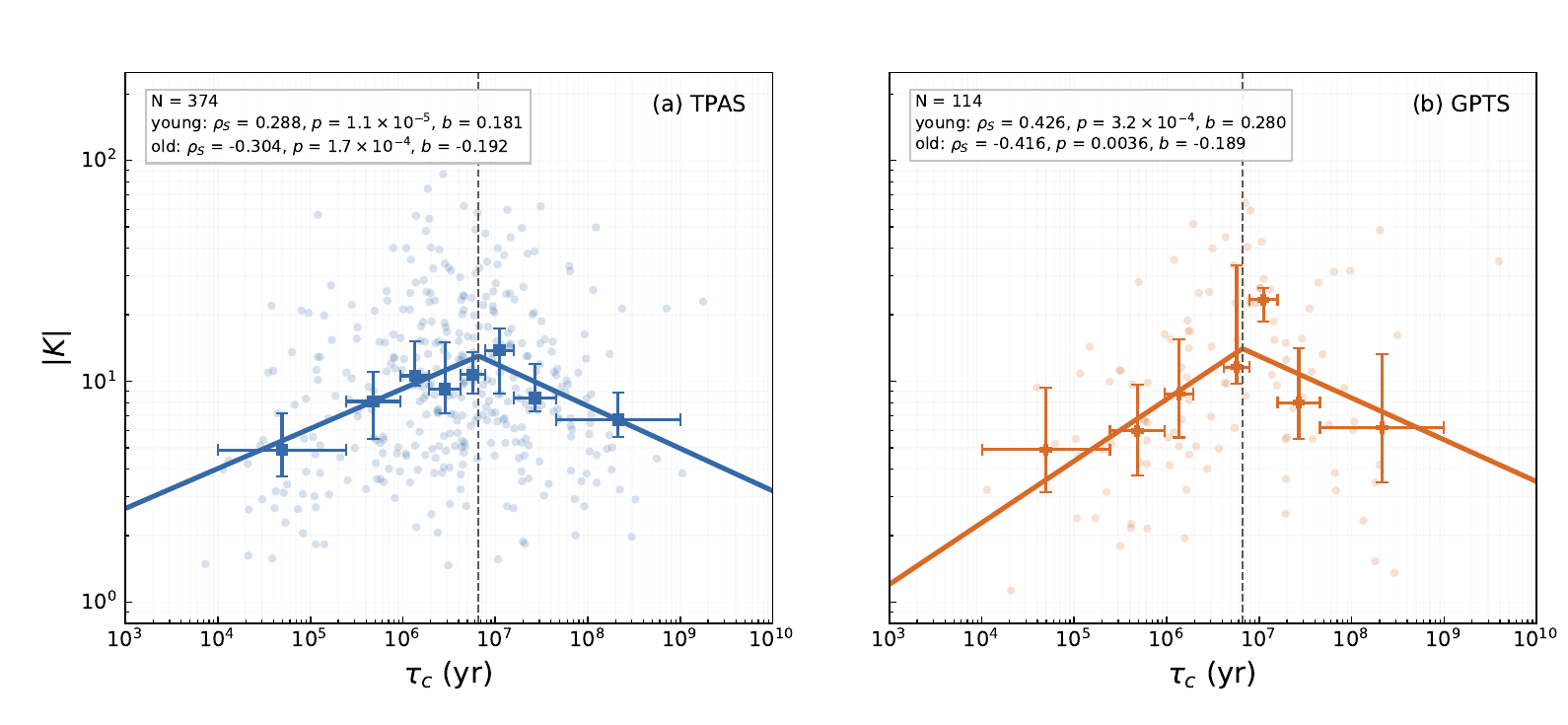}
\caption{
\(|K|\) versus characteristic age \rev{\(\tau_c\)}, shown separately for the TPAS
(left, blue) and GPTS (right, orange) samples. Faint points are
individual observations; darker symbols and error bars show binned medians and
their 95 per cent bootstrap confidence intervals in the same eight adaptive
bins from \(10^4\) to \(10^{9}\,\mathrm{yr}\), defined from the pooled age
distribution. The seven internal edges are the 12.5, 25, 37.5, 50, 62.5, 75 and 87.5 per cent quantiles of the pooled \(\log_{10}\tau_c\) distribution; the same edges are used for both samples. In each bin, the median \(|K|\) and its 95 per cent bootstrap confidence interval are calculated separately for TPAS and GPTS using 5,000 resamples with replacement. Bins with fewer than ten observations are not connected. The
solid curves of the corresponding sample colour are continuous two-slope fits
in \rev{\(\log_{10}|K|\)--\(\log_{10}\tau_c\)} space; the breakpoint (dashed vertical
line) is selected in TPAS and held fixed for GPTS. Text boxes give the rank
{correlations and the two continuous-model slopes.}
}
\par\smallskip\noindent\textit{Alt text: \rev{Two panels show the magnitude of the PA gradient at the inflection point, \(|K|\), against characteristic age, with TPAS in blue on the left and GPTS in orange on the right.} Faint points represent individual observations; darker symbols and error bars show binned medians with 95 per cent bootstrap intervals. Each panel includes a same-colour two-slope fitted curve, a dashed breakpoint, and rank-correlation statistics.}
\label{fig:F8}
\end{figure*}

Higher linear-polarization fractions occur mainly at shorter periods and
larger \(|\beta|\). As a descriptive complement, Fig.~\ref{fig:F7}(b) shows
the numbers of pulsars with \(L/I\geq0.5\) and \(L/I<0.5\) in different
\(|\beta|\) intervals. The ratio \(N_{\rm high}/N_{\rm low}\) increases with
\(|\beta|\) in TPAS (Spearman \(\rho=0.90\), \(p=0.037\)) and shows a weaker,
non-significant increase in GPTS (\(\rho=0.60\), \(p=0.285\)). 
Highly linearly polarized sources are therefore more common at larger
\(|\beta|\) in TPAS, while the corresponding GPTS trend is weaker. Because
the ratios are based on only a small number of \(|\beta|\) bins, we use
Fig.~\ref{fig:F7}(b) only as a descriptive representation of the
polarization--geometry relation. To examine the period--polarization relation at similar viewing geometries,
we select \(2^\circ\leq|\beta|<6^\circ\), comprising 135 TPAS and 53 GPTS
observations. This interval was selected from the \(P\)--\(|\beta|\)
distribution, without reference to \(L/I\), to retain broad period coverage
while limiting the range of viewing geometries. Within this interval, we
fitted a multiple ordinary-least-squares regression of \(L/I\) on
\(\log_{10}P\), \(\log_{10}|\beta|\), and sample membership, using
pulsar-clustered standard errors to calculate the 95 per cent confidence
intervals and \(p\)-values. The TPAS and GPTS subsamples were also fitted
separately using the same model without the sample-membership term. The
\(\log_{10}|\beta|\) term is included within this restricted \(|\beta|\) interval
only as a covariate for the period--polarization comparison and is not
interpreted as an independent test of the \(|\beta|\) dependence.
\rev{The} combined sample gives a decrease in \(L/I\) of 0.18 per decade increase in
\(P\), with a 95 per cent confidence interval of \([-0.258,-0.096]\). The
corresponding decreases are 0.23 in TPAS
(\(p=8.06\times10^{-7}\)) and 0.04 in GPTS (\(p=0.536\)). Thus, the period
dependence in the combined fit is driven primarily by TPAS, whereas GPTS
alone does not show a statistically significant period dependence.

The observed distribution may reflect a combination of viewing geometry,
intrinsic emission properties, and magnetospheric propagation. Shorter-period
pulsars have smaller light-cylinder radii, so a given emission altitude
corresponds to a larger fraction of \(R_{\rm LC}\). In addition, larger
\(|\beta|\) may, in some geometries, sample outer field lines or
higher-altitude emission
\citep[e.g.,][]{2006MNRAS.368.1856J,2007MNRAS.380.1678K}. If the
polarization-limiting region does not move outward by a comparable amount, a
higher emission altitude could reduce the radial separation between the
emission and polarization-limiting regions, potentially limiting the
\rev{distance over which magnetospheric propagation can modify the
polarization}.
Propagation calculations show that wave-mode coupling near the
polarization-limiting region, together with other magnetospheric propagation
effects, can substantially modify the emergent polarization
\citep[e.g.,][]{2006MNRAS.366.1539P,2010MNRAS.403..569W}. Coherent or incoherent superposition of orthogonally polarized modes, as well
as the superposition of polarized radiation originating from different
emission heights or emitting regions, can also reduce the net linear
polarization, as illustrated by the OPM-related PA bridges described in
Section~\ref{sec:S42}
\citep[e.g.,][]{1997A&A...327..155G,2015MNRAS.448..771W}. Young and energetic
pulsars have also been reported to show high linear-polarization fractions
together with relatively high radio-emission altitudes
(\citealp{2006MNRAS.368.1856J}; {\citealp{2008MNRAS.391.1210W}}), and higher emission altitude has been suggested
as one possible reason why their polarization may be less strongly modified
before escaping the magnetosphere (\citealp{2021MNRAS.505.4483S}).

Neither \(P\) nor \(|\beta|\) uniquely determines the emission altitude or
magnetospheric propagation conditions. The observed linear-polarization
trends should therefore be treated as empirical associations that may reflect
viewing geometry, selection effects, intrinsic emission, and propagation.

\subsection{{Statistical relation between \texorpdfstring{\(|K|\)}{|K|} and characteristic age}}
\label{sec:S57}

Previous studies have suggested that the magnetic inclination angle,
\(\alpha\), may gradually evolve toward alignment on Myr time-scales
\citep{1970ApJ...160L..11G,1998MNRAS.298..625T}. Subsequent statistical
analyses based on pulse width and the \rev{steepest PA gradient} have also found
behaviour consistent with this picture
\citep[e.g.,][]{1986ApJ...307..535C,1991ApJ...380..550X}.
Meanwhile, the beam radius, \(\rho\), has been suggested to evolve with spin
period, possibly reflecting changes in emission height or a contraction of the
open magnetic-field-line region
\citep[e.g.,][]{1993ApJ...405..285R,2007MNRAS.380.1678K}. However, the
relatively limited sample sizes of earlier studies have kept these trends uncertain.

For this analysis, we adopt the standard definition of the characteristic age,
\rev{\(\tau_c=P/(2\dot P)\)}, where both \(P\) and \(\dot P\) are taken from
version 2.8.0 of the ATNF Pulsar Catalogue
(\citealt{2005AJ....129.1993M}).
The characteristic age is an approximate spin-down timescale based on simplifying assumptions and may differ substantially from age estimates obtained using independent methods, such as kinematic ages {\citep{2013MNRAS.430.2281N}}.
The values of \(P\) and \(\dot P\) are given in columns~(3) and (4) of
Table~{\ref{tab:catalog}}, respectively. Positive
\(\dot P\) values are available for all 374 TPAS and 114 GPTS observations,
yielding 488 observations for the characteristic-age analysis. The remaining
32 GPTS entries lack a usable positive \(\dot P\), mostly because recent GPPS
sources do not yet have timing-derived values in ATNF.

{If \(\alpha\) and \(\rho\) exhibit age-dependent changes
\citep{1983MNRAS.205..281C}, and if a representative
\rev{impact angle \(\beta\)} \(\simeq \rho/2\) is adopted \citep{1986ApJ...307..535C},
equation~\ref{eq:pa_slope} gives}
\begin{equation}
|K| \equiv
\left|\frac{\mathrm{d}\psi}{\mathrm{d}\phi}\right|_{\max}
\simeq \left|\frac{\sin\alpha}{\sin(\rho/2)}\right| .
\label{eq:k}
\end{equation}
Thus, under this approximation, \(|K|\) depends on both \rev{\(\alpha\)} and the beam radius. As discussed in Section~\ref{sec:S33}, \(|K|\) can be constrained relatively robustly for pulsars with smooth PA swings, making it useful for population-level comparisons.

The characteristic-age analysis therefore includes 488 polarization observations. In
Fig.~\ref{fig:F8}(a), the TPAS binned medians rise from young ages to a broad
maximum near \(10^{6}\)--\(10^{7}\,\mathrm{yr}\), before declining at older
ages; the blue two-slope curve summarizes this pattern. Fig.~\ref{fig:F8}(b)
shows the corresponding GPTS medians and the orange fixed-breakpoint curve. This
feature is not driven only by a few large \(|K|\) values: the \(|K|\)
distributions are right-skewed (skewness 3.34 for TPAS and 1.67 for GPTS), so
means are more tail-sensitive than medians. As an additional robustness check,
{when the number of adaptive bins defined in log-age space is varied from six to ten}, the location of the median maximum remains
stable at \rev{\(\tau_c\sim10^{6}\)--\(10^{7}\,\mathrm{yr}\)}.

We tested the shape without using the plotted bin values. In the TPAS
sample, a continuous two-slope fit to \(\log_{10}|K|\) versus
\rev{\(\log_{10}\tau_c\)}, with the breakpoint searched only between the 20th and 80th
percentiles and at least 40 sources on each side, selects
\rev{\(\tau_c=6.6\times10^{6}\,\mathrm{yr}\)}. Hereafter, `young' and `old' refer to
sources below and above this TPAS-selected breakpoint, respectively. The slopes below and above the breakpoint are positive and
negative, respectively (\(0.181\) and \(-0.192\)); the segmented model is
preferred over a single line by {\(\Delta\mathrm{BIC}=21.0\), with the BIC penalty including the searched breakpoint.} The segmented analysis treats the
representative KDE-mode \(|K|\) values as point estimates and does not
propagate the individual RVM posterior uncertainties into the population
regression. These tests support a non-monotonic empirical trend in TPAS rather than an artefact of the adopted age binning.

The separately acquired, partially overlapping GPTS sample provides a cross-sample
reproducibility check because the TPAS-selected breakpoint was held fixed rather
than refitted. Holding the TPAS breakpoint fixed, the GPTS data show a positive
rank correlation below the breakpoint (\(N=67\), \(\rho_{\rm S}=0.426\), \(p=3.2\times10^{-4}\)) and
a negative rank correlation above the breakpoint (\(N=47\), \(\rho_{\rm S}=-0.416\),
\(p=0.0036\)). {Using the same continuous two-slope model as for TPAS, with the TPAS breakpoint held fixed, the GPTS slopes are \(0.280\) below and \(-0.189\) above the breakpoint.} These sign reversals are also shown in
the statistics box and the orange curve in Fig.~\ref{fig:F8}(b). Thus,
the GPTS sample shows a qualitatively compatible turnover under the fixed-breakpoint
analysis. Because TPAS and GPTS share 40 pulsars, this agreement should be
interpreted as a cross-sample reproducibility check rather than an independent
test of age-dependent change. As an additional overlap check, we removed all
40 pulsars shared with TPAS from GPTS. The remaining 106 GPTS observations
retain a positive width--\(|\beta|\) association (\(\rho_{\rm S}=0.436\)).
For the 74 non-overlapping GPTS observations with positive \(\dot P\), the
fixed-breakpoint age analysis retains positive and negative slopes of \(0.282\) and
\(-0.143\), respectively. Thus, the qualitative GPTS behaviour is not driven
solely by the shared pulsars, although the reduced sample provides a less
precise test.

The non-monotonic association may reflect departures from a simple fixed-cone beam description across the observed age range. Extended or otherwise non-conical emission geometries, together with changes in emission properties, are possible explanations for the observed pattern \citep[e.g.,][]{1988MNRAS.234..477L,2007MNRAS.380.1678K}. Because $|K|$ depends on both $\alpha$ and $\beta$, its relation with
$\tau_c$ suggests a broader population-level connection between pulsar
viewing geometry and characteristic age. This trend may provide useful
clues to geometric evolution, while future modelling of selection effects
and age-dependent radio detectability can help clarify its physical origin.

\begin{figure}
\centering
\hspace*{-0.3cm}
\includegraphics[width=0.45\textwidth]{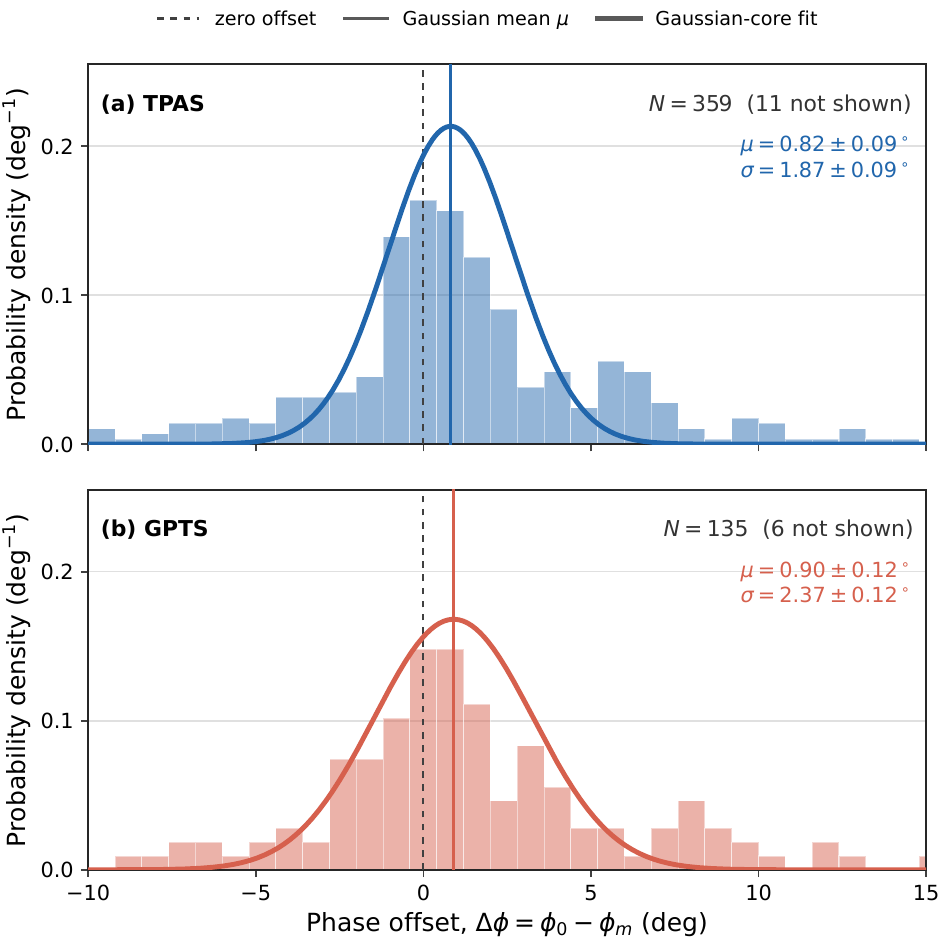}
\caption{
Phase-offset distributions, \(\Delta\phi=\phi_0-\phi_m\), for the TPAS
(blue) and GPTS (orange) samples after excluding profiles with
\(W_{3\sigma}>W_{95}=73.74^\circ\), the linearly interpolated 95th percentile
of the pooled width distribution. Histograms are shown over
\(\Delta\phi\in[-10,15]\). Solid curves show Gaussian-core fits to the binned histograms, and vertical lines mark the fitted means. The quoted \(N\) values refer to the width-filtered
samples; 11 TPAS and 6 GPTS observations outside the displayed range are omitted.
}
\par\smallskip\noindent\textit{Alt text: Histograms of position‑angle inflection‑point offsets for the TPAS and GPTS selected pulsars, with fitted Gaussian-core curves and vertical lines showing their mean offsets.}
\label{fig:F9}
\end{figure}

\subsection{Profile asymmetry and relativistic effects}
\label{sec:S58}

\citet{1991ApJ...370..643B} showed that relativistic aberration and
retardation (A/R) effects shift the position angle (PA) inflection point,
\(\phi_0\), relative to the \rev{profile-midpoint phase}. We define the \rev{profile-midpoint
phase}, \(\phi_m\), as the midpoint between the leading and trailing
edges of the smoothed total-intensity profile at the \(3\sigma\) threshold.
Thus, \(\Delta\phi=\phi_0-\phi_m\), with \(\phi_0\) and \(\phi_m\) listed in
columns~(8) and (12), respectively, of Table~{\ref{tab:catalog}}. Because it is
related to emission height and spin period, this offset has often been used to
estimate radio emission heights {under the assumption of a simple A/R interpretation}
\citep[e.g.,][]{2025ApJ...983..179S}.
In the first-order BCW A/R framework, which assumes low emission altitude, an
approximately dipolar field, and a \rev{profile midpoint} that represents the magnetic
meridian, the separation between the PA inflection point and the \rev{profile midpoint}
is approximately \(4r/R_{\rm LC}\)
\citep{2008MNRAS.391..859D},
where \(R_{\rm LC}=cP/(2\pi)\). The
corresponding emission-height estimate is
\begin{equation}
r_{\rm em}\simeq \frac{cP}{8\pi}\Delta\phi_{\rm AR},
\end{equation}
where \(c\) is the speed of light, \(P\) is the spin period, and
\(\Delta\phi_{\rm AR}\) is the A/R-induced phase shift in radians. Under the
increasing pulse-phase convention adopted here, positive \(\Delta\phi\) means
that the PA inflection point lags the \rev{profile midpoint}. When the emission altitude
approaches \(0.1R_{\rm LC}\), finite-altitude effects and magnetic-field
sweepback corrections can make this simple estimate unreliable
\citep{2012ApJ...755..137C}.

This interpretation assumes that the adopted \rev{profile midpoint} traces the
magnetic meridian; in practice, the location of the meridional plane inferred
from the intensity profile can be uncertain \citep[e.g.,][]{2009MNRAS.393.1617K}, whereas pulsar profiles are often asymmetric because of
rotational distortion, magnetospheric propagation, asymmetric beam structure,
or superposed components from different altitudes
\citep[e.g.,][]{2007MNRAS.380.1678K,2010MNRAS.405..509D,2010MNRAS.403..569W}.
Telescope sensitivity and threshold truncation can additionally bias the profile
edges. If these profile-dependent effects have no preferred sign across the population,
they would be expected mainly to broaden the \(\Delta\phi\) distribution,
whereas A/R is expected to introduce a systematic positive shift. The observed
\(\Delta\phi\) should therefore be regarded as the combined result of a systematic
A/R contribution and profile-dependent effects; for an individual pulsar, these
two contributions cannot be disentangled from \(\Delta\phi\) alone. For
extremely wide profiles, different components may originate over a broader
range of emission heights. At high altitudes, rotation can sweep back the
magnetic field and emission direction, changing the location where the emission
beam crosses the line of sight, the \rev{intensity-profile midpoint}, and the PA
inflection point \citep{2012ApJ...755..137C}. Rather than adopting an absolute
width cutoff, we define extremely wide profiles empirically from the combined
\(W_{3\sigma}\) distribution of the TPAS and GPTS samples. Using the
linear-interpolation definition of the 95th percentile, we obtain
\(W_{95}=73.74^\circ\) and exclude observations with
\(W_{3\sigma}>W_{95}\). This removes 26/520 (5.0 per cent) profiles, including
15/374 (4.0 per cent) TPAS and 11/146 (7.5 per cent) GPTS observations, leaving 359 TPAS
and 135 GPTS observations for the phase-offset analysis.

Fig.~\ref{fig:F9} shows the \(\Delta\phi\) distributions of
the TPAS and GPTS samples after this selection.
In the TPAS sample, 221/359 (61.6 per cent) observations have positive offsets
and 138/359 (38.4 per cent) have negative offsets. For GPTS, 84/135
(62.2 per cent) observations have positive offsets and 51/135 (37.8 per cent)
have negative offsets. The values annotated in Fig.~\ref{fig:F9} are obtained by least-squares Gaussian-core fits to the binned phase-offset histograms: \(\mu=(0.82\pm0.09)^\circ\) and \(\sigma=(1.87\pm0.09)^\circ\) for TPAS, and \(\mu=(0.90\pm0.12)^\circ\) and \(\sigma=(2.37\pm0.12)^\circ\) for GPTS. For reference, the raw width-filtered offsets have means (sample standard deviations) of \(0.86^\circ\) (SD \(4.88^\circ\)) for TPAS and \(1.72^\circ\) (SD \(6.40^\circ\)) for GPTS. Both samples exhibit extended positive tails in the raw phase-offset distribution, extending into the \(\Delta\phi\simeq5^\circ\)--\(10^\circ\) interval; these tails are also clearly visible in Fig.~\ref{fig:F9}.

The excess of positive offsets (about 62 per cent in both width-filtered subsamples) indicates
a systematic positive shift, consistent with the expected contribution from
A/R effects and the trend reported by \citet{2023MNRAS.520.4801J}. The
fitted Gaussian-core centres are approximately \(\mu\sim0.9^\circ\), consistent
with a small systematic positive shift superposed on broader profile-dependent
scatter.
If this offset is attributed entirely to A/R, the simple BCW relation gives a
characteristic emission-height scale of approximately \(94\,{\rm km}\) for
\(P=0.5\,{\rm s}\). The substantial fraction of negative offsets further
indicates that A/R effects alone cannot
explain all pulsars \citep{2008MNRAS.391..859D}; profile asymmetry arising from physical effects such as
rotational distortion and magnetospheric propagation may partially or fully
offset the intrinsic A/R shift \citep{2010MNRAS.405..509D,2010MNRAS.403..569W}.

\section{Conclusions}
\label{sec:S7}

We reanalysed the published MeerKAT and selected FAST pulsar polarization samples using a
common Bayesian RVM-fitting framework and a consistent analysis procedure. The
selected sample comprises 520 observations of 480 non-interpulse pulsars. Some
sources show continuous non-orthogonal PA bridges between nearly orthogonal
branches, sometimes with reduced linear polarization or enhanced circular
polarization. Such behaviour is consistent with partially coherent mode
superposition or propagation-induced mode coupling and may cause the PA
traverse to deviate from a simple RVM. Sources with irregular PA variations for which an
underlying RVM traverse could not be identified were excluded from the
statistical sample. Comparison of common sources shows that the
cross-telescope reproducibility of RVM-derived quantities is strongly
parameter dependent: \rev{\(|K|\)} shows the strongest cross-telescope rank correlation,
\rev{\(|\beta|\)} is also comparatively robust, whereas \rev{\(\alpha\)} is more sensitive to limited PA
coverage and \(\alpha\)--\(\beta\) degeneracy. Beyond the limitations inherent
in RVM parameter estimation, differences in observing frequency,
signal-to-noise ratio, observing epoch, and sample composition may also
contribute to cross-telescope inconsistencies; their relative effects are not
further quantified or disentangled here.

Despite their different sky coverage and the small number of pulsars in
common, the two independently observed samples recover several
population-level trends, albeit with differing statistical strengths.
Pulse width increases with \rev{\(|\beta|\)}, even after stratification by
spin period and folded \rev{\(\alpha\)}. This is opposite to the prediction of the
simplest fixed-cone beam model and is consistent with extended or non-conical
emission geometries. 
In the combined sample, the linear-polarization fraction shows a period
dependence and a descriptive trend with viewing geometry, although the period dependence is driven
primarily by TPAS and is not statistically significant in GPTS alone. In addition, \(|K|\)
rises and then declines with characteristic age, providing an empirical clue
to possible age-dependent changes in emission geometry or magnetospheric
properties. The PA-inflection-point offset distributions are likewise similar
in the two samples: both are dominated by positive offsets from the \rev{profile
midpoint}, consistent with a population-level contribution from aberration and
retardation. Negative offsets and the broad distributions indicate that
asymmetric beam structure, finite emission altitude, and
sensitivity-dependent profile truncation can substantially affect individual
sources. Thus, \(\Delta\phi\) is useful for population statistics but should
not be treated as a unique emission-height estimator for an individual pulsar
without additional profile constraints or multi-frequency information.
Selection effects arising from the observational samples, sensitivity limits,
profile measurements, and RVM-solution selection may also influence these
population-level relations and should be considered in their interpretation.
Accordingly, these results should be regarded as empirical associations within
the RVM-selected sample, rather than as unbiased representations of the
underlying pulsar population. Overall, \rev{\(|K|\)} and \rev{\(|\beta|\)} provide more reproducible cross-telescope
measures than \rev{\(\alpha\)}, while the combined samples reveal consistent
population-level associations among pulsar geometry, polarization, and spin
properties over a broader range of parameter space.

\section*{Acknowledgements}

This work is supported by the National Natural Science Foundation
of China (NSFC Grant No.~12133004), the Guangdong Science and Technology Project (2024B1212080003), and the National SKA Program of China
(No.~2020SKA0120101). H. L. is supported by the Graduate Innovation
Ability Training Program of Guangzhou University
(Project No.~225040201-79). R.L. and S.Q. Z. are supported by the National
Natural Science Foundation of China (NSFC Grant No.~12303042)
and the Guangdong Provincial Natural Science Foundation (Grant No. 2026A1515030042).

\section*{Data availability}

This paper is based on previously published data, as described in Section~\ref{sec:S2}. Supplementary data for Table~{\ref{tab:catalog}} are available online at \textit{MNRAS}. Diagnostic plots for every retained observation, together with a worked example and materials for reproducing the RVM fitting procedure, are available on Zenodo at
\href{https://doi.org/10.5281/zenodo.21870243}{10.5281/zenodo.21870243}

\bibliographystyle{mnras}
% Keep reference-list entries in the standard style with blue hyperlinks.
\makeatletter
\let\originalbibitem\bibitem
\renewcommand{\bibitem}[2][]{%
  \normalcolor\normalfont
  \hypersetup{allcolors=blue}% reset hyperlink colour for each entry
  \originalbibitem[#1]{#2}}
\makeatother
\bibliography{refs}

@article{2023RAA....23j4002W,
	adsurl = {https://ui.adsabs.harvard.edu/abs/2023RAA....23j4002W},
	archiveprefix = {arXiv},
	author = {{Wang}, P.~F. and {Han}, J.~L. and {Xu}, J. and {Wang}, C. and {Yan}, Y. and {Jing}, W.~C. and {Su}, W.~Q. and {Zhou}, D.~J. and {Wang}, T.},
	doi = {10.1088/1674-4527/acea1f},
	eid = {104002},
	eprint = {2307.10340},
	journal = {RAA},
	month = oct,
	number = {10},
	pages = {104002},
	primaryclass = {astro-ph.HE},
	title = {{FAST Pulsar Database. I. Polarization Profiles of 682 Pulsars}},
	volume = {23},
	year = 2023}

@article{2015MNRAS.446.3367R,
	adsurl = {https://ui.adsabs.harvard.edu/abs/2015MNRAS.446.3367R},
	archiveprefix = {arXiv},
	author = {{Rookyard}, S.~C. and {Weltevrede}, P. and {Johnston}, S.},
	doi = {10.1093/mnras/stu2236},
	eprint = {1410.3294},
	journal = {\mnras},
	month = feb,
	number = {4},
	pages = {3367-3388},
	primaryclass = {astro-ph.HE},
	title = {{Constraints on viewing geometries from radio observations of {\ensuremath{\gamma}}-ray-loud pulsars using a novel method}},
	volume = {446},
	year = 2015}

@article{1998MNRAS.298..625T,
	adsurl = {https://ui.adsabs.harvard.edu/abs/1998MNRAS.298..625T},
	author = {{Tauris}, T.~M. and {Manchester}, R.~N.},
	doi = {10.1046/j.1365-8711.1998.01369.x},
	journal = {\mnras},
	month = aug,
	number = {3},
	pages = {625-636},
	title = {{On the Evolution of Pulsar Beams}},
	volume = {298},
	year = 1998}

@article{2008MNRAS.391.1210W,
	adsurl = {https://ui.adsabs.harvard.edu/abs/2008MNRAS.391.1210W},
	archiveprefix = {arXiv},
	author = {{Weltevrede}, Patrick and {Johnston}, Simon},
	doi = {10.1111/j.1365-2966.2008.13950.x},
	eprint = {0809.2438},
	journal = {\mnras},
	month = dec,
	number = {3},
	pages = {1210-1226},
	primaryclass = {astro-ph},
	title = {{Profile and polarization characteristics of energetic pulsars}},
	volume = {391},
	year = 2008}

@article{2006MNRAS.366.1539P,
	adsurl = {https://ui.adsabs.harvard.edu/abs/2006MNRAS.366.1539P},
	archiveprefix = {arXiv},
	author = {{Petrova}, S.~A.},
	doi = {10.1111/j.1365-2966.2005.09941.x},
	eprint = {astro-ph/0512140},
	journal = {\mnras},
	month = mar,
	number = {4},
	pages = {1539-1550},
	primaryclass = {astro-ph},
	title = {{Polarization transfer in a pulsar magnetosphere}},
	volume = {366},
	year = 2006}

@article{1984ApJS...55..247S,
	adsurl = {https://ui.adsabs.harvard.edu/abs/1984ApJS...55..247S},
	author = {{Stinebring}, D.~R. and {Cordes}, J.~M. and {Rankin}, J.~M. and {Weisberg}, J.~M. and {Boriakoff}, V.},
	doi = {10.1086/190954},
	journal = {\apjs},
	month = jun,
	pages = {247-277},
	title = {{Pulsar polarization fluctuations. I. 1404 MHz statistical summaries.}},
	volume = {55},
	year = 1984}

@article{2023MNRAS.525..840O,
	adsurl = {https://ui.adsabs.harvard.edu/abs/2023MNRAS.525..840O},
	archiveprefix = {arXiv},
	author = {{Oswald}, L.~S. and {Karastergiou}, A. and {Johnston}, S.},
	doi = {10.1093/mnras/stad2271},
	eprint = {2307.14265},
	journal = {\mnras},
	month = oct,
	number = {1},
	pages = {840-853},
	primaryclass = {astro-ph.HE},
	title = {{Pulsar polarization: a partial-coherence model}},
	volume = {525},
	year = 2023}

@article{2024NatAs...8..606L,
	adsurl = {https://ui.adsabs.harvard.edu/abs/2024NatAs...8..606L},
	archiveprefix = {arXiv},
	author = {{Lower}, Marcus E. and {Johnston}, Simon and {Lyutikov}, Maxim and {Melrose}, Donald B. and {Shannon}, Ryan M. and {Weltevrede}, Patrick and {Caleb}, Manisha and {Camilo}, Fernando and {Cameron}, Andrew D. and {Dai}, Shi and {Hobbs}, George and {Li}, Di and {Rajwade}, Kaustubh M. and {Reynolds}, John E. and {Sarkissian}, John M. and {Stappers}, Benjamin W.},
	doi = {10.1038/s41550-024-02225-8},
	eprint = {2311.04195},
	journal = {Nat. Astron.},
	month = may,
	pages = {606-616},
	primaryclass = {astro-ph.HE},
	title = {{Linear to circular conversion in the polarized radio emission of a magnetar}},
	volume = {8},
	year = 2024}

@article{1980ApJS...42..143B,
	adsurl = {https://ui.adsabs.harvard.edu/abs/1980ApJS...42..143B},
	author = {{Backer}, D.~C. and {Rankin}, J.~M.},
	doi = {10.1086/190647},
	journal = {\apjs},
	month = jan,
	pages = {143-173},
	title = {{Statistical summaries of polarized pulsar radiation.}},
	volume = {42},
	year = 1980}

@article{2009MNRAS.392L..60K,
	adsurl = {https://ui.adsabs.harvard.edu/abs/2009MNRAS.392L..60K},
	archiveprefix = {arXiv},
	author = {{Karastergiou}, A.},
	doi = {10.1111/j.1745-3933.2008.00585.x},
	eprint = {0901.1826},
	journal = {\mnras},
	month = jan,
	number = {1},
	pages = {L60-L64},
	primaryclass = {astro-ph.SR},
	title = {{The complex polarization angles of radio pulsars: orthogonal jumps and interstellar scattering}},
	volume = {392},
	year = 2009}

@article{1988MNRAS.234..477L,
	adsurl = {https://ui.adsabs.harvard.edu/abs/1988MNRAS.234..477L},
	author = {{Lyne}, A.~G. and {Manchester}, R.~N.},
	doi = {10.1093/mnras/234.3.477},
	journal = {\mnras},
	month = oct,
	pages = {477-508},
	title = {{The shape of pulsar radio beams.}},
	volume = {234},
	year = 1988}

@article{1993ApJ...405..285R,
	adsurl = {https://ui.adsabs.harvard.edu/abs/1993ApJ...405..285R},
	author = {{Rankin}, Joanna M.},
	doi = {10.1086/172361},
	journal = {\apj},
	month = mar,
	pages = {285},
	title = {{Toward an Empirical Theory of Pulsar Emission. VI. The Geometry of the Conal Emission Region}},
	volume = {405},
	year = 1993}

@article{1970ApJ...160L..11G,
	adsurl = {https://ui.adsabs.harvard.edu/abs/1970ApJ...160L..11G},
	author = {{Goldreich}, Peter},
	doi = {10.1086/180513},
	journal = {\apj},
	month = apr,
	pages = {L11},
	title = {{Neutron Star Crusts and Alignment of Magnetic Axes in Pulsars}},
	volume = {160},
	year = 1970}

@article{2010MNRAS.402.1317Y,
	adsurl = {https://ui.adsabs.harvard.edu/abs/2010MNRAS.402.1317Y},
	archiveprefix = {arXiv},
	author = {{Young}, M.~D.~T. and {Chan}, L.~S. and {Burman}, R.~R. and {Blair}, D.~G.},
	doi = {10.1111/j.1365-2966.2009.15972.x},
	eprint = {0911.0502},
	journal = {\mnras},
	month = feb,
	number = {2},
	pages = {1317-1329},
	primaryclass = {astro-ph.HE},
	title = {{Pulsar magnetic alignment and the pulsewidth-age relation}},
	volume = {402},
	year = 2010}

@article{1983MNRAS.205..281C,
	adsurl = {https://ui.adsabs.harvard.edu/abs/1983MNRAS.205..281C},
	author = {{Candy}, B.~N. and {Blair}, D.~G.},
	doi = {10.1093/mnras/205.2.281},
	journal = {\mnras},
	month = oct,
	pages = {281-284},
	title = {{The evolution of radio pulsars.}},
	volume = {205},
	year = 1983}

@article{1986ApJ...307..535C,
	adsurl = {https://ui.adsabs.harvard.edu/abs/1986ApJ...307..535C},
	author = {{Candy}, B.~N. and {Blair}, D.~G.},
	doi = {10.1086/164441},
	journal = {\apj},
	month = aug,
	pages = {535},
	title = {{The Evolution of Radio Pulsars}},
	volume = {307},
	year = 1986}

@article{2005AJ....129.1993M,
	adsurl = {https://ui.adsabs.harvard.edu/abs/2005AJ....129.1993M},
	archiveprefix = {arXiv},
	author = {{Manchester}, R.~N. and {Hobbs}, G.~B. and {Teoh}, A. and {Hobbs}, M.},
	doi = {10.1086/428488},
	eprint = {astro-ph/0412641},
	journal = {\aj},
	month = apr,
	number = {4},
	pages = {1993-2006},
	primaryclass = {astro-ph},
	title = {{The Australia Telescope National Facility Pulsar Catalogue}},
	volume = {129},
	year = 2005}

@article{2020MNRAS.495L.118D,
	author = {{Dyks}, J.},
	adsurl = {https://ui.adsabs.harvard.edu/abs/2020MNRAS.495L.118D},
	doi = {10.1093/mnrasl/slaa073},
	journal = {\mnras},
	pages = {L118-L122},
	title = {{Artefacts of circumpolar cartography in radio pulsar polarization}},
	volume = {495},
	year = 2020}

@article{2008MNRAS.391..859D,
	adsurl = {https://ui.adsabs.harvard.edu/abs/2008MNRAS.391..859D},
	archiveprefix = {arXiv},
	author = {{Dyks}, J.},
	doi = {10.1111/j.1365-2966.2008.13923.x},
	eprint = {0806.0554},
	journal = {\mnras},
	month = dec,
	number = {2},
	pages = {859-868},
	primaryclass = {astro-ph},
	title = {{Altitude-dependent polarization in radio pulsars}},
	volume = {391},
	year = 2008}

@article{1983ApJ...274..333R,
	adsurl = {https://ui.adsabs.harvard.edu/abs/1983ApJ...274..333R},
	author = {{Rankin}, J.~M.},
	doi = {10.1086/161450},
	journal = {\apj},
	month = nov,
	pages = {333-358},
	title = {{Toward an empirical theory of pulsar emission. I. Morphological taxonomy.}},
	volume = {274},
	year = 1983}

@article{2012MNRAS.425..814B,
	adsurl = {https://ui.adsabs.harvard.edu/abs/2012MNRAS.425..814B},
	archiveprefix = {arXiv},
	author = {{Beskin}, V.~S. and {Philippov}, A.~A.},
	doi = {10.1111/j.1365-2966.2012.20988.x},
	eprint = {1107.3775},
	journal = {\mnras},
	month = sep,
	number = {2},
	pages = {814-840},
	primaryclass = {astro-ph.HE},
	title = {{On the mean profiles of radio pulsars - I. Theory of propagation effects}},
	volume = {425},
	year = 2012}

@article{1991ApJ...380..550X,
	adsurl = {https://ui.adsabs.harvard.edu/abs/1991ApJ...380..550X},
	author = {{Xu}, Wen and {Wu}, Xinji},
	doi = {10.1086/170612},
	journal = {\apj},
	month = oct,
	pages = {550},
	title = {{The K Parameter and Evolution of the Radio Pulsars}},
	volume = {380},
	year = 1991}

@article{2019MNRAS.490.4565J,
	adsurl = {https://ui.adsabs.harvard.edu/abs/2019MNRAS.490.4565J},
	archiveprefix = {arXiv},
	author = {{Johnston}, Simon and {Kramer}, Michael},
	doi = {10.1093/mnras/stz2865},
	eprint = {1910.04550},
	journal = {\mnras},
	month = dec,
	number = {4},
	pages = {4565-4574},
	primaryclass = {astro-ph.HE},
	title = {{On the beam properties of radio pulsars with interpulse emission}},
	volume = {490},
	year = 2019}

@article{1986ApJ...302..120A,
	adsurl = {https://ui.adsabs.harvard.edu/abs/1986ApJ...302..120A},
	author = {{Arons}, J. and {Barnard}, J.~J.},
	doi = {10.1086/163978},
	journal = {\apj},
	month = mar,
	pages = {120},
	title = {{Wave Propagation in Pulsar Magnetospheres: Dispersion Relations and Normal Modes of Plasmas in Superstrong Magnetic Fields}},
	volume = {302},
	year = 1986}

@article{2022ARA&A..60..495P,
	adsurl = {https://ui.adsabs.harvard.edu/abs/2022ARA&A..60..495P},
	author = {{Philippov}, A. and {Kramer}, M.},
	doi = {10.1146/annurev-astro-052920-112338},
	journal = {\araa},
	month = aug,
	pages = {495-558},
	title = {{Pulsar Magnetospheres and Their Radiation}},
	volume = {60},
	year = 2022}

@article{1975PASA....2..334M,
	adsurl = {https://ui.adsabs.harvard.edu/abs/1975PASA....2..334M},
	author = {{Manchester}, R.~N.},
	doi = {10.1017/S132335800001417X},
	journal = {\pasa},
	month = oct,
	number = {6},
	pages = {334-336},
	title = {{Orthogonal Polarization in Pulsar Radio Emission}},
	volume = {2},
	year = 1975}

@article{1969ApJ...158L...1E,
	author = {{Ekers}, R.~D. and {Moffet}, A.~T.},
	journal = {\apjl},
	pages = {L1},
	title = {{Polarization of Pulsating Radio Sources}},
	volume = {158},
	year = 1969}

@article{2023MNRAS.520.4961O,
	adsurl = {https://ui.adsabs.harvard.edu/abs/2023MNRAS.520.4961O},
	archiveprefix = {arXiv},
	author = {{Oswald}, L.~S. and {Johnston}, S. and {Karastergiou}, A. and {Dai}, S. and {Kerr}, M. and {Lower}, M.~E. and {Manchester}, R.~N. and {Shannon}, R.~M. and {Sobey}, C. and {Weltevrede}, P.},
	doi = {10.1093/mnras/stad070},
	eprint = {2301.05628},
	journal = {\mnras},
	month = apr,
	number = {4},
	pages = {4961-4980},
	primaryclass = {astro-ph.HE},
	title = {{Pulsar polarization: a broad-band population view with the Parkes Ultra-Wideband receiver}},
	volume = {520},
	year = 2023}

@article{2026MNRAS.546ag164D,
	adsurl = {https://ui.adsabs.harvard.edu/abs/2026MNRAS.546ag164D},
	author = {{Deng}, G.~G. and {Wang}, H.~G. and {Tong}, H.},
	doi = {10.1093/mnras/stag164},
	eid = {stag164},
	journal = {\mnras},
	month = mar,
	number = {3},
	pages = {stag164},
	title = {{Revisiting the shape of radio emission beam from pulsars}},
	volume = {546},
	year = 2026}

@article{2025AA704A214J,
	adsurl = {https://ui.adsabs.harvard.edu/abs/2025A&A...704A.214J},
	author = {{Jaroenjittichai}, P. and {Johnston}, S. and {Dai}, S. and {Kerr}, M. and {Lower}, M.~E. and {Manchester}, R.~N. and {Oswald}, L.~S. and {Shannon}, R.~M. and {Sobey}, C. and {Weltevrede}, P.},
	doi = {10.1051/0004-6361/202555535},
	eid = {A214},
	journal = {\aap},
	month = sep,
	pages = {A214},
	title = {{Frequency evolution of pulsar emission: Further evidence for fan beam model}},
	volume = {704},
	year = 2025}

@article{2025RAA....25k5021T,
	adsurl = {https://ui.adsabs.harvard.edu/abs/2025RAA....25k5021T},
	archiveprefix = {arXiv},
	author = {{Tong}, H. and {Wang}, H.~G.},
	doi = {10.1088/1674-4527/ae05f9},
	eid = {115021},
	eprint = {2507.04200},
	journal = {RAA},
	month = nov,
	number = {11},
	pages = {115021},
	primaryclass = {astro-ph.HE},
	title = {{Pulsar Radio Emission Height as a Function of Phase}},
	volume = {25},
	year = 2025}

@article{2010MNRAS.403..569W,
	adsurl = {https://ui.adsabs.harvard.edu/abs/2010MNRAS.403..569W},
	archiveprefix = {arXiv},
	author = {{Wang}, Chen and {Lai}, Dong and {Han}, Jinlin},
	doi = {10.1111/j.1365-2966.2009.16074.x},
	eprint = {0910.2793},
	journal = {\mnras},
	month = apr,
	number = {2},
	pages = {569-588},
	primaryclass = {astro-ph.HE},
	title = {{Polarization changes of pulsars due to wave propagation through magnetospheres}},
	volume = {403},
	year = 2010}

@article{2002ApJ...577..322M,
	adsurl = {https://ui.adsabs.harvard.edu/abs/2002ApJ...577..322M},
	archiveprefix = {arXiv},
	author = {{Mitra}, Dipanjan and {Rankin}, Joanna M.},
	doi = {10.1086/342136},
	eprint = {astro-ph/0205356},
	journal = {\apj},
	month = sep,
	number = {1},
	pages = {322-336},
	primaryclass = {astro-ph},
	title = {{Toward an Empirical Theory of Pulsar Emission. VII. On the Spectral Behavior of Conal Beam Radii and Emission Heights}},
	volume = {577},
	year = 2002}

@article{2001ApJ...555...31G,
	adsurl = {https://ui.adsabs.harvard.edu/abs/2001ApJ...555...31G},
	archiveprefix = {arXiv},
	author = {{Gangadhara}, R.~T. and {Gupta}, Y.},
	doi = {10.1086/321439},
	eprint = {astro-ph/0103109},
	journal = {\apj},
	month = jul,
	number = {1},
	pages = {31-39},
	primaryclass = {astro-ph},
	title = {{Understanding the Radio Emission Geometry of PSR B0329+54}},
	volume = {555},
	year = 2001}

@article{2006MNRAS.368.1856J,
	adsurl = {https://ui.adsabs.harvard.edu/abs/2006MNRAS.368.1856J},
	archiveprefix = {arXiv},
	author = {{Johnston}, Simon and {Weisberg}, Joel M.},
	doi = {10.1111/j.1365-2966.2006.10263.x},
	eprint = {astro-ph/0603037},
	journal = {\mnras},
	month = jun,
	number = {4},
	pages = {1856-1870},
	primaryclass = {astro-ph},
	title = {{Profile morphology and polarization of young pulsars}},
	volume = {368},
	year = 2006}

@article{2007MNRAS.380.1678K,
	adsurl = {https://ui.adsabs.harvard.edu/abs/2007MNRAS.380.1678K},
	archiveprefix = {arXiv},
	author = {{Karastergiou}, Aris and {Johnston}, Simon},
	doi = {10.1111/j.1365-2966.2007.12237.x},
	eprint = {0707.2547},
	journal = {\mnras},
	month = oct,
	number = {4},
	pages = {1678-1684},
	primaryclass = {astro-ph},
	title = {{An empirical model for the beams of radio pulsars}},
	volume = {380},
	year = 2007}

@article{2020RAA....20...64J,
	adsurl = {https://ui.adsabs.harvard.edu/abs/2020RAA....20...64J},
	archiveprefix = {arXiv},
	author = {{Jiang}, Peng and {Tang}, Ning-Yu and {Hou}, Li-Gang and {Liu}, Meng-Ting and {Kr{\v{c}}o}, Marko and {Qian}, Lei and {Sun}, Jing-Hai and {Ching}, Tao-Chung and {Liu}, Bin and {Duan}, Yan and {Yue}, You-Ling and {Gan}, Heng-Qian and {Yao}, Rui and {Li}, Hui and {Pan}, Gao-Feng and {Yu}, Dong-Jun and {Liu}, Hong-Fei and {Li}, Di and {Peng}, Bo and {Yan}, Jun and {FAST Collaboration}},
	doi = {10.1088/1674-4527/20/5/64},
	eid = {064},
	eprint = {2002.01786},
	journal = {RAA},
	month = may,
	number = {5},
	pages = {064},
	primaryclass = {astro-ph.IM},
	title = {{The fundamental performance of FAST with 19-beam receiver at L band}},
	volume = {20},
	year = 2020}

@article{2021MNRAS.505.4483S,
	adsurl = {https://ui.adsabs.harvard.edu/abs/2021MNRAS.505.4483S},
	archiveprefix = {arXiv},
	author = {{Serylak}, M. and {Johnston}, S. and {Kramer}, M. and {Buchner}, S. and {Karastergiou}, A. and {Keith}, M.~J. and {Parthasarathy}, A. and {Weltevrede}, P. and {Bailes}, M. and {Barr}, E.~D. and {Camilo}, F. and {Geyer}, M. and {Hugo}, B.~V. and {Jameson}, A. and {Reardon}, D.~J. and {Shannon}, R.~M. and {Spiewak}, R. and {van Straten}, W. and {Venkatraman Krishnan}, V.},
	doi = {10.1093/mnras/staa2811},
	eprint = {2009.05797},
	journal = {\mnras},
	month = aug,
	number = {3},
	pages = {4483-4495},
	primaryclass = {astro-ph.HE},
	title = {{The thousand-pulsar-array programme on MeerKAT IV: Polarization properties of young, energetic pulsars}},
	volume = {505},
	year = 2021}

@article{2024MNRAS.530.4839J,
	adsurl = {https://ui.adsabs.harvard.edu/abs/2024MNRAS.530.4839J},
	archiveprefix = {arXiv},
	author = {{Johnston}, Simon and {Mitra}, Dipanjan and {Keith}, Michael J. and {Oswald}, Lucy S. and {Karastergiou}, Aris},
	doi = {10.1093/mnras/stae1175},
	eprint = {2404.10254},
	journal = {\mnras},
	month = jun,
	number = {4},
	pages = {4839-4849},
	primaryclass = {astro-ph.HE},
	title = {{The Thousand-Pulsar-Array programme on MeerKAT - XIV. On the high linearly polarized pulsar signals}},
	volume = {530},
	year = 2024}

@article{2014ApJ...789...73W,
	adsurl = {https://ui.adsabs.harvard.edu/abs/2014ApJ...789...73W},
	archiveprefix = {arXiv},
	author = {{Wang}, H.~G. and {Pi}, F.~P. and {Zheng}, X.~P. and {Deng}, C.~L. and {Wen}, S.~Q. and {Ye}, F. and {Guan}, K.~Y. and {Liu}, Y. and {Xu}, L.~Q.},
	doi = {10.1088/0004-637X/789/1/73},
	eid = {73},
	eprint = {1405.6825},
	journal = {\apj},
	month = jul,
	number = {1},
	pages = {73},
	primaryclass = {astro-ph.HE},
	title = {{A Fan Beam Model for Radio Pulsars. I. Observational Evidence}},
	volume = {789},
	year = 2014}

@article{2023MNRAS.520.4801J,
	adsurl = {https://ui.adsabs.harvard.edu/abs/2023MNRAS.520.4801J},
	archiveprefix = {arXiv},
	author = {{Johnston}, S. and {Kramer}, M. and {Karastergiou}, A. and {Keith}, M.~J. and {Oswald}, L.~S. and {Parthasarathy}, A. and {Weltevrede}, P.},
	doi = {10.1093/mnras/stac3636},
	eprint = {2212.03988},
	journal = {\mnras},
	month = apr,
	number = {4},
	pages = {4801-4814},
	primaryclass = {astro-ph.HE},
	title = {{The Thousand-Pulsar-Array programme on MeerKAT - XI. Application of the rotating vector model}},
	volume = {520},
	year = 2023}

@article{1991ApJ...370..643B,
	adsurl = {https://ui.adsabs.harvard.edu/abs/1991ApJ...370..643B},
	author = {{Blaskiewicz}, M. and {Cordes}, J.~M. and {Wasserman}, I.},
	doi = {10.1086/169850},
	journal = {\apj},
	month = apr,
	pages = {643},
	title = {{A Relativistic Model of Pulsar Polarization}},
	volume = {370},
	year = 1991}

@article{1969ApL.....3..225R,
	adsurl = {https://ui.adsabs.harvard.edu/abs/1969ApL.....3..225R},
	author = {{Radhakrishnan}, V. and {Cooke}, D.~J.},
	journal = {\aplett},
	month = jan,
	pages = {225},
	title = {{Magnetic Poles and the Polarization Structure of Pulsar Radiation}},
	volume = {3},
	year = 1969}

@article{1978ApJ...222.1006C,
	adsurl = {https://ui.adsabs.harvard.edu/abs/1978ApJ...222.1006C},
	author = {{Cordes}, J.~M.},
	doi = {10.1086/156218},
	journal = {\apj},
	month = jun,
	pages = {1006-1011},
	title = {{Observational limits on the location of pulsar emission regions.}},
	volume = {222},
	year = 1978}

@article{1969ApJ...157..869G,
	adsurl = {https://ui.adsabs.harvard.edu/abs/1969ApJ...157..869G},
	author = {{Goldreich}, Peter and {Julian}, William H.},
	doi = {10.1086/150119},
	journal = {\apj},
	month = aug,
	pages = {869},
	title = {{Pulsar Electrodynamics}},
	volume = {157},
	year = 1969}

@article{2014ApJS..215...11C,
	adsurl = {https://ui.adsabs.harvard.edu/abs/2014ApJS..215...11C},
	archiveprefix = {arXiv},
	author = {{Chen}, J.~L. and {Wang}, H.~G.},
	doi = {10.1088/0067-0049/215/1/11},
	eid = {11},
	eprint = {1406.5841},
	journal = {\apjs},
	month = nov,
	number = {1},
	pages = {11},
	primaryclass = {astro-ph.HE},
	title = {{Frequency Dependence of Pulse Width for 150 Radio Normal Pulsars}},
	volume = {215},
	year = 2014}

@article{2025ApJ...985...57W,
	adsurl = {https://ui.adsabs.harvard.edu/abs/2025ApJ...985...57W},
	archiveprefix = {arXiv},
	author = {{Wang}, P.~F. and {Han}, J.~L.},
	doi = {10.3847/1538-4357/adc9a6},
	eid = {57},
	eprint = {2504.06545},
	journal = {\apj},
	month = may,
	number = {1},
	pages = {57},
	primaryclass = {astro-ph.HE},
	title = {{Radio Emission across the Entire Rotation Phases of Pulsars}},
	volume = {985},
	year = 2025}

@article{2001ApJ...553..341E,
	adsurl = {https://ui.adsabs.harvard.edu/abs/2001ApJ...553..341E},
	archiveprefix = {arXiv},
	author = {{Everett}, J.~E. and {Weisberg}, J.~M.},
	doi = {10.1086/320652},
	eprint = {astro-ph/0009266},
	journal = {\apj},
	month = may,
	number = {1},
	pages = {341-357},
	primaryclass = {astro-ph},
	title = {{Emission Beam Geometry of Selected Pulsars Derived from Average Pulse Polarization Data}},
	volume = {553},
	year = 2001}

@article{1993A&A...274..968N,
	adsurl = {https://ui.adsabs.harvard.edu/abs/1993A&A...274..968N},
	author = {{Naghizadeh-Khouei}, J. and {Clarke}, D.},
	journal = {\aap},
	month = jul,
	pages = {968},
	title = {{On the statistical behaviour of the position angle of linear polarization}},
	volume = {274},
	year = 1993}

@article{2021RAA....21..107H,
	adsurl = {https://ui.adsabs.harvard.edu/abs/2021RAA....21..107H},
	archiveprefix = {arXiv},
	author = {{Han}, J.~L. and {Wang}, Chen and {Wang}, P.~F. and {Wang}, Tao and {Zhou}, D.~J. and {Sun}, Jing-Hai and {Yan}, Yi and {Su}, Wei-Qi and {Jing}, Wei-Cong and {Chen}, Xue and {Gao}, X.~Y. and {Hou}, Li-Gang and {Xu}, Jun and {Lee}, K.~J. and {Wang}, Na and {Jiang}, Peng and {Xu}, Ren-Xin and {Yan}, Jun and {Gan}, Heng-Qian and {Guan}, Xin and {Huang}, Wen-Jun and {Jiang}, Jin-Chen and {Li}, Hui and {Men}, Yun-Peng and {Sun}, Chun and {Wang}, Bo-Jun and {Wang}, H.~G. and {Wang}, Shuang-Qiang and {Xie}, Jin-Tao and {Xu}, Heng and {Yao}, Rui and {You}, Xiao-Peng and {Yu}, D.~J. and {Yuan}, Jian-Ping and {Yuen}, Rai and {Zhang}, Chun-Feng and {Zhu}, Yan},
	doi = {10.1088/1674-4527/21/5/107},
	eid = {107},
	eprint = {2105.08460},
	journal = {RAA},
	month = jun,
	number = {5},
	pages = {107},
	primaryclass = {astro-ph.HE},
	title = {{The FAST Galactic Plane Pulsar Snapshot survey: I. Project design and pulsar discoveries}},
	volume = {21},
	year = 2021}

@article{2023MNRAS.520.4582P,
	adsurl = {https://ui.adsabs.harvard.edu/abs/2023MNRAS.520.4582P},
	archiveprefix = {arXiv},
	author = {{Posselt}, B. and {Karastergiou}, A. and {Johnston}, S. and {Parthasarathy}, A. and {Oswald}, L.~S. and {Main}, R.~A. and {Basu}, A. and {Keith}, M.~J. and {Song}, X. and {Weltevrede}, P. and {Tiburzi}, C. and {Bailes}, M. and {Buchner}, S. and {Geyer}, M. and {Kramer}, M. and {Spiewak}, R. and {Krishnan}, V. Venkatraman},
	doi = {10.1093/mnras/stac3383},
	eprint = {2211.11849},
	journal = {\mnras},
	month = apr,
	number = {3},
	pages = {4582-4600},
	primaryclass = {astro-ph.HE},
	title = {{The Thousand Pulsar Array program on MeerKAT - IX. The time-averaged properties of the observed pulsar population}},
	volume = {520},
	year = 2023}

@article{2025ApJ...983..179S,
	adsurl = {https://ui.adsabs.harvard.edu/abs/2025ApJ...983..179S},
	archiveprefix = {arXiv},
	author = {{Sun}, S.~N. and {Wang}, N. and {Yan}, W.~M. and {Wang}, S.~Q.},
	doi = {10.3847/1538-4357/adc254},
	eid = {179},
	eprint = {2503.13824},
	journal = {\apj},
	month = apr,
	number = {2},
	pages = {179},
	primaryclass = {astro-ph.HE},
	title = {{The Emission Geometry of Pulsars with Interpulses}},
	volume = {983},
	year = 2025}

@article{2004PASA...21..302H,
	adsurl = {https://ui.adsabs.harvard.edu/abs/2004PASA...21..302H},
	archiveprefix = {arXiv},
	author = {{Hotan}, A.~W. and {van Straten}, W. and {Manchester}, R.~N.},
	doi = {10.1071/AS04022},
	eprint = {astro-ph/0404549},
	journal = {\pasa},
	month = jan,
	number = {3},
	pages = {302-309},
	primaryclass = {astro-ph},
	title = {{PSRCHIVE and PSRFITS: An Open Approach to Radio Pulsar Data Storage and Analysis}},
	volume = {21},
	year = 2004}

@article{2019ApJS..241...27A,
	adsurl = {https://ui.adsabs.harvard.edu/abs/2019ApJS..241...27A},
	archiveprefix = {arXiv},
	author = {{Ashton}, Gregory and {H{\"u}bner}, Moritz and {Lasky}, Paul D. and {Talbot}, Colm and {Ackley}, Kendall and {Biscoveanu}, Sylvia and {Chu}, Qi and {Divakarla}, Atul and {Easter}, Paul J. and {Goncharov}, Boris and {Hernandez Vivanco}, Francisco and {Harms}, Jan and {Lower}, Marcus E. and {Meadors}, Grant D. and {Melchor}, Denyz and {Payne}, Ethan and {Pitkin}, Matthew D. and {Powell}, Jade and {Sarin}, Nikhil and {Smith}, Rory J.~E. and {Thrane}, Eric},
	doi = {10.3847/1538-4365/ab06fc},
	eid = {27},
	eprint = {1811.02042},
	journal = {\apjs},
	month = apr,
	number = {2},
	pages = {27},
	primaryclass = {astro-ph.IM},
	title = {{BILBY: A User-friendly Bayesian Inference Library for Gravitational-wave Astronomy}},
	volume = {241},
	year = 2019}

@article{1984A&A...132..312G,
	adsurl = {https://ui.adsabs.harvard.edu/abs/1984A&A...132..312G},
	author = {{Gil}, J. and {Gronkowski}, P. and {Rudnicki}, W.},
	journal = {\aap},
	month = mar,
	pages = {312-316},
	title = {{Geometry of the emission region of PSR 0950+08.}},
	volume = {132},
	year = 1984}

@article{2010MNRAS.405..509D,
	adsurl = {https://ui.adsabs.harvard.edu/abs/2010MNRAS.405..509D},
	archiveprefix = {arXiv},
	author = {{Dyks}, J. and {Wright}, G.~A.~E. and {Demorest}, P.},
	doi = {10.1111/j.1365-2966.2010.16462.x},
	eprint = {0911.3798},
	journal = {\mnras},
	month = jun,
	number = {1},
	pages = {509-519},
	primaryclass = {astro-ph.HE},
	title = {{Rotational asymmetry of pulsar profiles}},
	volume = {405},
	year = 2010}

@book{Silverman1986,
	address = {London},
	author = {Silverman, Bernard W.},
	publisher = {Chapman and Hall},
	series = {Monographs on Statistics and Applied Probability},
	title = {Density Estimation for Statistics and Data Analysis},
	volume = {26},
	year = {1986}}

@article{2017MNRAS.466.2325A,
	adsurl = {https://ui.adsabs.harvard.edu/abs/2017MNRAS.466.2325A},
	archiveprefix = {arXiv},
	author = {{Arzamasskiy}, L.~I. and {Beskin}, V.~S. and {Pirov}, K.~K.},
	doi = {10.1093/mnras/stw3139},
	eprint = {1612.04820},
	journal = {\mnras},
	month = apr,
	number = {2},
	pages = {2325-2336},
	primaryclass = {astro-ph.HE},
	title = {{Statistics of interpulse radio pulsars: the key to solving the alignment/counter-alignment problem}},
	volume = {466},
	year = 2017}

@article{1997A&A...327..155G,
	adsurl = {https://ui.adsabs.harvard.edu/abs/1997A&A...327..155G},
	archiveprefix = {arXiv},
	author = {{Gangadhara}, R.~T.},
	doi = {10.48550/arXiv.astro-ph/9707168},
	eprint = {astro-ph/9707168},
	journal = {\aap},
	month = nov,
	pages = {155-166},
	primaryclass = {astro-ph},
	title = {{Orthogonal polarization mode phenomenon in pulsars.}},
	volume = {327},
	year = 1997}

@article{2020MNRAS.493.3132S,
	adsurl = {https://ui.adsabs.harvard.edu/abs/2020MNRAS.493.3132S},
	archiveprefix = {arXiv},
	author = {{Speagle}, Joshua S.},
	doi = {10.1093/mnras/staa278},
	eprint = {1904.02180},
	journal = {\mnras},
	month = apr,
	number = {3},
	pages = {3132-3158},
	primaryclass = {astro-ph.IM},
	title = {{DYNESTY: a dynamic nested sampling package for estimating Bayesian posteriors and evidences}},
	volume = {493},
	year = 2020}

@article{2023MNRAS.520..314W,
  author = {Wahl, H. and Rankin, J. M. and Venkataraman, A. and Olszanski, T.},
  title = {Radio pulsar emission-beam geometry at low frequency: {LOFAR} High-Band Survey sources studied using Arecibo at 1.4 GHz and 327 MHz},
  journal = {\mnras},
  year = {2023},
  volume = {520},
  number = {1},
  pages = {314--321},
  doi = {10.1093/mnras/stac3613}
}

@article{2011MNRAS.415.1703C,
  author = {{Chung}, C. T. Y. and {Melatos}, A.},
  title = {Stokes tomography of radio pulsar magnetospheres -- {II}. Millisecond pulsars},
  journal = {\mnras},
  year = {2011},
  volume = {415},
  number = {2},
  pages = {1703--1737},
  doi = {10.1111/j.1365-2966.2011.18815.x}
}

@article{2012ApJ...755..137C,
  author = {{Craig}, H. A. and {Romani}, R. W.},
  title = {Altitude Limits for Rotating Vector Model Fitting of Pulsar Polarization},
  journal = {\apj},
  year = {2012},
  volume = {755},
  number = {2},
  pages = {137},
  doi = {10.1088/0004-637X/755/2/137}
}

@article{2009MNRAS.393.1617K,
  author = {{Krzeszowski}, K. and {Mitra}, D. and {Gupta}, Y. and {Kijak}, J. and {Gil}, J. and {Acharyya}, A.},
  title = {On the aberration--retardation effects in pulsars},
  journal = {\mnras},
  year = {2009},
  volume = {393},
  number = {4},
  pages = {1617--1624},
  doi = {10.1111/j.1365-2966.2008.14287.x}
}

@article{1997MNRAS.288..631K,
  author = {{Kijak}, J. and {Gil}, J.},
  title = {Radio emission altitudes in pulsar magnetospheres},
  journal = {\mnras},
  year = {1997},
  volume = {288},
  number = {3},
  pages = {631--637},
  doi = {10.1093/mnras/288.3.631}
}

@article{2015MNRAS.448..771W,
  author = {{Wang}, P. F. and {Wang}, C. and {Han}, J. L.},
  title = {On the frequency dependence of pulsar linear polarization},
  journal = {\mnras},
  year = {2015},
  volume = {448},
  number = {1},
  pages = {771--780},
  doi = {10.1093/mnras/stu2765}
}

@article{2013MNRAS.430.2281N,
  author = {{Noutsos}, A. and {Schnitzeler}, D. H. F. M. and {Keane}, E. F. and {Kramer}, M. and {Johnston}, S.},
  title = {Pulsar spin--velocity alignment: kinematic ages, birth periods and braking indices},
  journal = {\mnras},
  year = {2013},
  volume = {430},
  number = {3},
  pages = {2281--2301},
  doi = {10.1093/mnras/stt047}
}

\appendix

\onecolumn

\section{Uncertainty in Pulse-width Measurements}
\label{app:width_uncertainty}

The uncertainty in $W_{3\sigma}$ was estimated using first-order
error propagation, accounting for intensity noise and finite
phase-sampling resolution.
The pulse boundaries were identified from the smoothed profile
using the $3\sigma_{I,\rm raw}$ threshold. The noise-induced
edge-position uncertainties are approximated by

\begin{equation}
\sigma_{\phi,\rm L}=\frac{\sigma_{I,s}}{g_{\rm L}},
\qquad
\sigma_{\phi,\rm T}=\frac{\sigma_{I,s}}{g_{\rm T}}.
\end{equation}

Here, $\sigma_{I,s}$ is the off-pulse rms noise of the smoothed
profile, and $g_{\rm L}$ and $g_{\rm T}$ are the absolute local
intensity gradients of the smoothed profile at the leading and
trailing crossings of the $3\sigma_{I,\rm raw}$ threshold,
respectively.
Assuming independent edge-position errors, the noise contribution
to the width variance is

\begin{equation}
\sigma_{W,\rm noise}^{2}
=
\sigma_{I,s}^{2}
\left(
\frac{1}{g_{\rm L}^{2}}
+
\frac{1}{g_{\rm T}^{2}}
\right).
\end{equation}

As an approximate treatment of finite phase sampling, we
assume independent, uniformly distributed sub-bin position
offsets at the leading and trailing edges. Each edge
contributes a variance of $\Delta\phi_{\rm bin}^{2}/12$,
giving a total phase-sampling contribution of
$\sigma_{W,\rm res}^{2}=\Delta\phi_{\rm bin}^{2}/6$.
Here, $\Delta\phi_{\rm bin}=360^\circ/N_{\rm bin}$ is the
phase-bin spacing, and $N_{\rm bin}$ is the number of
bins per rotation.
Treating the noise and phase-sampling contributions as
independent, we combine them in quadrature to obtain
the final uncertainty:

\begin{equation}
\sigma_{W,3\sigma}
=
\sqrt{
\sigma_{I,s}^{2}
\left(
\frac{1}{g_{\rm L}^{2}}
+
\frac{1}{g_{\rm T}^{2}}
\right)
+
\frac{\Delta\phi_{\rm bin}^{2}}{6}
}.
\end{equation}

\section{Representative RVM Fits}
\label{app:rvmfits}

\begin{center}
\makeatletter\let\@makecaption\SFB@makefigurecaption\makeatother
\includegraphics[width=0.9\textwidth]{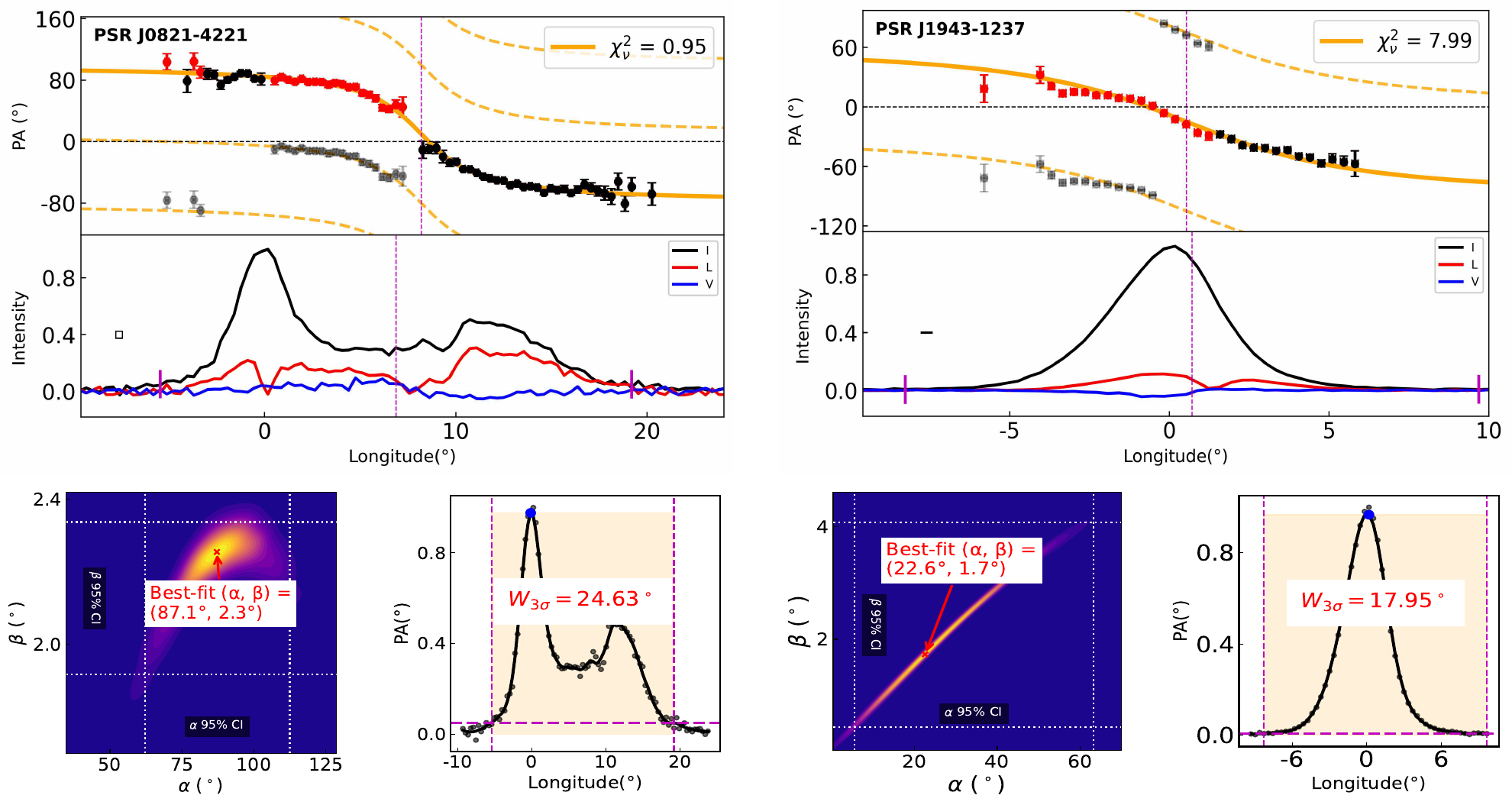}
\captionof{figure}{RVM fits for PSRs J0821$-$4221 (left) and J1943$-$1237 (right).
In each case, the top panel shows the polarization profiles and S-shaped PA curves with clear OPM behaviour. Black and semi-transparent points denote the observed PAs, while red points are values unwrapped by $\pm n\times90^\circ$; the semi-transparent points are excluded from the fit. The solid orange curve shows the adopted KDE-mode RVM, with dashed curves indicating solutions shifted by $\pm90^\circ$. The lower panels present the normalized profiles of total intensity $I$ (black), linear polarization ($L$, red), and circular polarization ($V$, blue), with magenta markers indicating the $3\sigma$ pulse window. A black rectangle illustrates the width of one phase bin and the $3\sigma_I$ noise level. In the bottom panels, the left shows the $(\alpha,\beta)$ posterior, where colours indicate fit quality and the formal conditional 95 per cent credible intervals are marked by white dashed lines; the red cross indicates the adopted KDE-mode estimate. The right shows the smoothed intensity profile used to measure the pulse width $W_{3\sigma}$.
}
\par\smallskip\noindent\textit{Alt text: Detailed RVM-fit diagnostics for PSRs J0821-4221 and J1943-1237. Each source has a position-angle and polarization-profile panel, a posterior distribution for $\alpha$ and $\beta$, and a smoothed intensity profile used to measure pulse width.}
\label{fig:FA1}
\end{center}

\clearpage
\begin{landscape}
\section{Pulsar Properties and RVM-derived Quantities}

\normalfont\normalsize
\setlength{\tabcolsep}{0pt}
\vspace*{-6pt}
\renewcommand{\arraystretch}{1.3}
\newcommand{\BName}[1]{\ifcsname BName@#1\endcsname\csname BName@#1\endcsname\else--\fi}
\expandafter\def\csname BName@J0151-0635\endcsname{B0148-06}
\expandafter\def\csname BName@J0358+5413\endcsname{B0355+54}
\expandafter\def\csname BName@J0452-1759\endcsname{B0450-18}
\newcounter{catalogtable}
\renewcommand{\thecatalogtable}{C1}
\refstepcounter{catalogtable}
\label{tab:catalog}

\noindent\begin{minipage}{0.86\paperheight}
\parbox{\linewidth}{%
\vspace{2pt} % 顶部间距
\textbf{Table~{\ref{tab:catalog}}.} \hspace{0.3em}\justifying
Results for 520 polarization observations of 480 unique pulsars, including geometric and polarization parameters. Only the first 20 rows are shown; the full machine-readable table is available as online supplementary material.
Column (1): PSR J-name. Column (2): traditional PSR B-name, where available.
Column (3): Spin period \(P\) (s).
Column (4): Period derivative \(\dot P\), in units of \(10^{-15}\,\mathrm{s\,s^{-1}}\), from
 the ATNF Pulsar Catalogue v2.8.0; dashes denote
entries without a defensible ATNF \(\dot P\) value.
Column (5): Telescope \(T\) used for the observation (M = MeerKAT; F = FAST).
Columns (6--9): Geometric parameters of the pulsar: magnetic inclination
angle \(\alpha_0\), impact angle \(\beta_0\), phase of the PA curve inflection
point \(\phi_0\), and reference PA \(\psi_0\) at the inflection point; the
calculation of the 95 per cent credible intervals for these parameters is described in
Section~\ref{sec:S34}.
Column (10): \rev{Signed PA gradient at the inflection point, \(K\), of the RVM curve}, as defined in
equation~\ref{eq:pa_slope}.
Column (11): Pulse width measured at the \(3\sigma\) threshold of the smoothed
total-intensity profile, \(W_{3\sigma}\).
Column (12): \rev{Profile-midpoint phase}, \(\phi_m\), defined as the midpoint of the
leading and trailing \(3\sigma\) edges of the smoothed total-intensity profile.
Column (13): Linear polarization fraction, \(L/I\).
Column (14): Absolute circular polarization fraction, \(|V|/I\).
Column (15): OPM type, indicating the number of observed orthogonal
polarization-mode jumps: N = none, S = single, D = double, M = multiple.
Column (16): \(\chi^2_\nu\).
Note: For pulsars observed by both FAST and MeerKAT, the two measurements are listed as separate entries. In the printed table, the PSR name, spin period, and period derivative are shown only for the first entry for each pulsar; uncertainties smaller than 0.05 in the corresponding tabulated units are also omitted. All information omitted from the printed table is retained in the machine-readable table.

\vspace{2pt}}% 底部间距
\par\smallskip
\begin{tabular*}{\linewidth}{@{\extracolsep{\fill}}*{16}{c}@{}}
\toprule \toprule

JNAME & BNAME & $P$ & $\dot P$ & $T$ & $\alpha_0$ & $\beta_0$ & $\phi_0$ & $\psi_0$ & $K$ & $W_{3\sigma}$ & $\phi_m$ & $L/I$ & $|V|/I$ & OPM & $\chi^2_\nu$ \\
 &  & (s) & ($10^{-15}$ s s$^{-1}$) &  & (\(^{\circ}\)) & (\(^{\circ}\)) & (\(^{\circ}\)) & (\(^{\circ}\)) & & (\(^{\circ}\)) & (\(^{\circ}\)) & (\%) & (\%) & & \\
(1) & (2) & (3) & (4) & (5) & (6) & (7) & (8) & (9) & (10) & (11) & (12) & (13) & (14) & (15) & (16) \\

\midrule

J0006+1834 & \BName{J0006+1834} & 0.694 & 2.10 & F & $12.3^{+5.1}_{-8.6}$ & $48.0^{+39.7}_{-34.9}$ & $-4.8^{+29.2}_{-21.5}$ & $-10.2^{+6.1}_{-8.9}$ & $0.3^{+0.1}_{-0.1}$ & $73.7\pm4.7$ & $-1.4$ & $96.0\pm1.7$ & $8.4\pm0.8$ & N & $1.4$ \\
J0045-7042 & \BName{J0045-7042} & 0.632 & 2.49 & M & $107.5^{+52.9}_{-76.2}$ & $3.6^{+0.5}_{-2.4}$ & $1.3^{+1.0}_{-1.3}$ & $-34.6^{+16.9}_{-14.9}$ & $15.2^{+2.7}_{-2.6}$ & $14.1\pm0.4$ & $-0.9$ & $32.9\pm2.3$ & $12.6\pm2.0$ & N & $1.3$ \\
J0058+4950 & \BName{J0058+4950} & 0.996 & 0.804 & F & $18.2^{+29.7}_{-13.9}$ & $1.4^{+2.0}_{-1.1}$ & $4.0^{+0.2}_{-0.2}$ & $-15.7^{+1.9}_{-1.9}$ & $12.5^{+0.5}_{-0.5}$ & $19.0\pm0.4$ & $2.8$ & $30.7\pm0.4$ & $15.2\pm0.3$ & S & $5.5$ \\
J0134-2937 & \BName{J0134-2937} & 0.137 & 0.0784 & M & $143.5^{+3.6}_{-3.0}$ & $-3.1^{+0.3}_{-0.3}$ & $-23.3^{+0.5}_{-0.7}$ & $-19.5^{+2.7}_{-5.2}$ & $-11.1^{+0.3}_{-0.3}$ & $31.7\pm0.4$ & $-10.7$ & $49.8\pm0.2$ & $20.7\pm0.2$ & N & $6.0$ \\
J0151-0635 & \BName{J0151-0635} & 1.465 & 0.443 & M & $109.9^{+6.2}_{-5.2}$ & $-5.7^{+0.4}_{-0.2}$ & $11.8^{+0.1}_{-0.1}$ & $36.7^{+0.4}_{-0.4}$ & $-9.5^{+0.2}_{-0.2}$ & $42.9\pm0.3$ & $11.4$ & $36.3\pm0.2$ & $7.2\pm0.1$ & N & $3.7$ \\
J0244+14 & \BName{J0244+14} & 2.128 & -- & F & $97.6^{+61.9}_{-65.2}$ & $1.9^{+0.2}_{-1.3}$ & $-1.6^{+0.4}_{-0.4}$ & $-4.0^{+9.3}_{-8.7}$ & $29.8^{+5.6}_{-5.1}$ & $12.7\pm0.5$ & $1.1$ & $21.5\pm1.0$ & $11.0\pm0.7$ & N & $1.6$ \\
J0343-3000 & \BName{J0343-3000} & 2.597 & 0.0391 & M & $169.0^{+7.9}_{-18.8}$ & $-2.8^{+2.1}_{-4.7}$ & $9.4^{+1.2}_{-0.7}$ & $76.0^{+3.1}_{-2.1}$ & $-3.8^{+0.1}_{-0.1}$ & $46.1\pm0.8$ & $2.5$ & $16.9\pm0.3$ & $3.7\pm0.2$ & N & $2.3$ \\
J0358+5413 & \BName{J0358+5413} & 0.156 & 4.39 & F & $128.3$ & $6.7$ & $7.8$ & $-10.8$ & $6.8$ & $89.2\pm0.2$ & $-6.8$ & $46.2$ & $8.4$ & N & $271.7$ \\
J0402+4825 & \BName{J0402+4825} & 0.512 & 0.275 & F & $168.8^{+8.2}_{-23.8}$ & $-1.3^{+1.0}_{-2.6}$ & $8.9^{+0.3}_{-0.2}$ & $31.5^{+1.6}_{-1.5}$ & $-8.5^{+0.3}_{-0.2}$ & $17.9\pm0.2$ & $7.0$ & $43.0\pm0.6$ & $9.5\pm0.5$ & N & $4.9$ \\
J0452-1759 & \BName{J0452-1759} & 0.549 & 5.75 & M & $73.7^{+2.5}_{-2.7}$ & $-9.3^{+0.1}_{-0.1}$ & $-3.3$ & $-12.5^{+0.1}_{-0.1}$ & $-5.9$ & $46.5\pm0.8$ & $-3.7$ & $18.2$ & $2.3$ & M & $66.7$ \\
J0453+1559 & -- & $0.046$ & $0.000186$ & F & $6.4^{+18.5}_{-3.7}$ & $0.2^{+0.5}_{-0.1}$ & $-5.5^{+0.1}_{-0.1}$ & $86.6^{+0.3}_{-0.3}$ & $34.9^{+0.7}_{-0.8}$ & $43.7\pm0.7$ & $3.2$ & $21.9\pm0.2$ & $2.8\pm0.2$ & D & $33.4$ \\
J0457+23 & -- & $0.505$ & $--$ & F & $8.6^{+27.6}_{-5.1}$ & $0.2^{+0.7}_{-0.1}$ & $10.2^{+0.2}_{-0.2}$ & $-37.4^{+1.8}_{-1.8}$ & $38.3^{+5.2}_{-5.5}$ & $52.2\pm1.0$ & $9.9$ & $32.6\pm0.6$ & $15.7\pm0.5$ & N & $2.7$ \\
J0459-0210 & -- & $1.133$ & $1.4$ & M & $11.6^{+21.3}_{-8.3}$ & $2.2^{+3.9}_{-1.6}$ & $-17.1^{+0.6}_{-1.2}$ & $89.6^{+0.4}_{-4.9}$ & $5.3^{+0.2}_{-0.2}$ & $15.8\pm0.2$ & $-4.2$ & $18.0\pm0.2$ & $12.1\pm0.2$ & S & $8.9$ \\
J0534-6703 & -- & $1.818$ & $425$ & M & $100.5^{+57.2}_{-76.3}$ & $-7.2^{+4.6}_{-1.3}$ & $-1.3^{+3.8}_{-3.8}$ & $-51.5^{+31.5}_{-35.6}$ & $-7.8^{+2.2}_{-2.4}$ & $7.4\pm0.2$ & $-0.7$ & $25.6\pm1.5$ & $13.9\pm1.2$ & N & $1.4$ \\
J0536-7543 & B0538-75 & $1.246$ & $0.575$ & M & $142.6^{+1.1}_{-1.1}$ & $2.2^{+0.1}_{-0.1}$ & $-10.6$ & $16.8$ & $15.5$ & $41.2\pm0.7$ & $-10.2$ & $51.2$ & $11.6$ & S & $119.6$ \\
J0538+2817 & -- & $0.143$ & $3.67$ & F & $40.7^{+0.2}_{-0.2}$ & $17.6^{+0.1}_{-0.1}$ & $21.6^{+0.2}_{-0.2}$ & $-62.6^{+0.4}_{-0.4}$ & $2.2$ & $85.3\pm1.1$ & $2.3$ & $97.1$ & $14.6$ & S & $8.8$ \\
J0543+2329 & B0540+23 & $0.246$ & $15.4$ & F & $114.9^{+5.9}_{-4.9}$ & $10.0^{+0.1}_{-0.2}$ & $29.6^{+5.6}_{-5.6}$ & $-67.3^{+36.9}_{-4.2}$ & $5.2^{+0.3}_{-0.3}$ & $34.1\pm0.4$ & $6.3$ & $53.4\pm0.5$ & $11.1\pm0.4$ & N & $2.0$ \\
 &  &  &  & M & $32.7^{+0.5}_{-0.7}$ & $8.7^{+0.1}_{-0.2}$ & $19.7^{+0.3}_{-0.2}$ & $-74.5^{+1.0}_{-1.2}$ & $3.6$ & $61.6\pm0.5$ & $6.7$ & $52.6$ & $11.2$ & N & $3.7$ \\
J0555-7056 & -- & $0.828$ & $5.96$ & M & $99.6^{+60.1}_{-65.6}$ & $-6.5^{+4.4}_{-0.6}$ & $6.7^{+2.6}_{-2.0}$ & $30.2^{+16.7}_{-11.7}$ & $-8.7^{+1.6}_{-1.6}$ & $15.1\pm0.3$ & $4.6$ & $24.3\pm2.1$ & $10.4\pm1.6$ & N & $1.7$ \\
J0608+1635 & -- & $0.946$ & $13.5$ & F & $97.3^{+57.4}_{-66.3}$ & $3.7^{+0.2}_{-2.1}$ & $-2.8^{+0.9}_{-0.7}$ & $27.4^{+11.7}_{-12.6}$ & $15.5^{+1.8}_{-2.1}$ & $13.4\pm0.4$ & $-0.5$ & $10.1\pm0.7$ & $9.2\pm0.5$ & N & $1.1$ \\
\addlinespace[2pt]
\multicolumn{16}{c}{\(\cdots\)} \\
\bottomrule

\end{tabular*}
\end{minipage}
\label{lastpage}
\end{landscape}
\normalsize

\end{document}